# Latency-Adjusted Physically Consistent Deep Learning for Short-Term Global Horizontal Irradiance Nowcasting for Solar Power

Sheetal Garg [1,2], Raghu Murtugudde [2,3], Biplab Banerjee[4], Subimal Ghosh[2,5,*]

[1]School of Computer Science, UPES, Dehradun, Uttarakhand – 248007, India

[2]Center for Climate Studies, Indian Institute of Technology Bombay, Mumbai 400076, India

[3]Earth System Science Interdisciplinary Centre (ESSIC)/DOAS, University of Maryland, College Park, MD, United States of America

[4]Centre of Studies in Resources Engineering, Indian Institute of Technology Bombay, Mumbai – 400076, India

[5]Department of Civil Engineering, Indian Institute of Technology Bombay, Mumbai 400076, India

[*]Corresponding Author Email: subimal@iitb.ac.in

## Abstract

Solar photovoltaic power is central to low-carbon energy systems, but its output is highly sensitive to cloud-driven variability in Global Horizontal Irradiance (GHI). Accurate GHI nowcasting is therefore essential for solar scheduling and grid management. While Numerical Weather Prediction systems such as GFS provide large-scale radiative guidance, their fixed update cycles, runtime, and dissemination delays limit their ability to capture rapidly evolving local cloud conditions essential for nowcasting. We develop a latency-aware, physically consistent ConvLSTM framework for satellite-based GHI nowcasting across four solar resource domains in western and central India. The framework uses 15-min, ~4-km

INSAT/MOSDAC observations from January 2020 to October 2025, including multispectral imagery, cloud mask, and INSAT-derived GHI fields. Physical consistency is introduced through solar geometry, daylight masking, illumination-corrected visible reflectance, clear-sky-index learning, and future clear-sky GHI reconstruction. Using the previous four hours of observations, the model forecasts GHI up to three hours ahead. With the approximate one-hour satellite data latency, the evaluation focuses on the operational 75–180 min horizon. Over all four regional domains and this latency-adjusted horizon, the model achieved a Mean absolute error (MAE) of 83.86 W $m^{-2}$, Root mean square error (RMSE) of 144.11 W $m^{-2}$, and normlaized root mean square error (nRMSE) of 30.42%, reducing RMSE by 47.10% relative to latency-adjusted GFS and 43.56% relative to the conventional approach of smart persistence. These results demonstrate that the proposed latency-aware satellite nowcasting can provide timely and substantially more accurate irradiance forecasts than conventional methods, enabling more reliable solar scheduling, grid balancing, and integration of variable renewable energy.

## 1. Introduction

Solar photovoltaic generation is becoming an increasingly important component of low-carbon energy systems, particularly in regions with abundant solar resources. However, photovoltaic output depends strongly on incoming solar radiation and can change rapidly when clouds form, move, or dissipate. Such cloud-driven fluctuations occur over timescales of minutes to hours, coinciding with the period over which electric power system operators schedule generation, balance supply and demand, and manage reserve requirements (Agüera-Pérez et al., 2024; Diagne et al., 2013; Inman et al., 2013; Yang et al., 2022). Global Horizontal Irradiance (GHI), defined as the total direct and diffuse shortwave solar irradiance incident on a horizontal surface, is a primary meteorological driver of photovoltaic generation. Although clear-sky irradiance follows a deterministic diurnal and seasonal cycle, cloud formation, advection, development, dissipation, and changes in cloud optical properties can produce sharp variations in GHI within minutes. Accurate GHI nowcasts over sub-hourly to hourly horizons are therefore important for short-range solar power scheduling and grid management (Gallo et al., 2022).

Solar energy is pivotal to India’s net zero goals and timelines, offering a scalable and increasingly cost-effective pathway to meet rapidly growing energy demand while reducing dependence on fossil fuels and supporting India’s commitments to the paris Agreement and its sustainable economic development dreams. Gujarat, Maharashtra, Madhya Pradesh, and Chhattisgarh are major contributors to India’s solar energy sector. According to state-wise installed renewable energy capacity statistics published by the Ministry of New and Renewable Energy, these four states together had approximately 61.9 GW of installed solar capacity as of 30 June 2026, representing about 38.2% of India’s total installed solar capacity of 162.15 GW (Ministry of New and Renewable Energy, 2026). Their substantial solar capacity makes these states operationally important to India’s long-term low-carbon transition and net-zero target for 2070 (Government of India, 2022). The regions also encompass semi-arid, coastal, tropical wet–dry, and monsoon-influenced climatic environments, based on Köppen–Geiger climate classification patterns over India (Beck et al., 2018). This combination of substantial solar capacity and contrasting cloud-evolution regimes provides a relevant testbed for evaluating short-range GHI nowcasting.

Short-term solar irradiance forecasting has commonly used persistence-based forecasts, numerical weather prediction models, satellite-motion-based methods, and deep-learning approaches using satellite image sequences. Conventional persistence assumes that the most recent GHI remains unchanged during the forecast period, whereas smart persistence preserves the initialization-time clear-sky index and reconstructs future GHI using future clear-sky irradiance (Gallo et al., 2022). Smart persistence is therefore more physically informed than conventional persistence because it accounts for deterministic changes in solar position and reduces the influence of the predictable diurnal solar cycle (Cui et al., 2024; Diagne et al., 2013; Inman et al., 2013; Liu et al., 2021). However, persistence-based forecasts do not explicitly represent cloud formation such as advection, dissipation, or changes in cloud optical properties after forecast initialization, which limits their usefulness during rapidly evolving cloud conditions.

Numerical weather prediction models are also used for solar irradiance forecasting, particularly from intra-day to day-ahead horizons. The Global Forecast System (GFS), for example, provides physically based meteorological and surface-radiation forecasts. However, for sub-hourly to hourly GHI nowcasting, NWP forecasts can be less responsive to local cloud variability because of fixed initialization cycles, model runtime, dissemination latency, and coarse spatial and temporal resolutions (Diagne et al., 2013; Hategan et al., 2023; National Centers for Environmental Prediction, n.d.; Yang et al., 2022). This underscores the need for the use of frequently updated satellite observations for operational short-range irradiance nowcasting. Geostationary satellites provide frequent and spatially continuous observations of evolving cloud fields. Visible reflectance, thermal-infrared brightness temperature, water-vapor observations, and cloud masks provide information on cloud reflectivity, cloud-top properties, atmospheric moisture, and cloud occurrence, all of which influence surface irradiance (Huang et al., 2019). Traditional satellite-based nowcasting methods, such as cloud-motion-vector and optical-flow approaches, estimate cloud displacement from consecutive images, but their performance can degrade when clouds form, grow, deform, or dissipate during the forecast period (Cui et al., 2024). Deep-learning approaches can learn cloud–irradiance evolution directly from satellite image sequences. Gallo et al., (2022) evaluated 3D-CNN and ConvLSTM models for satellite-based solar radiation forecasting at 15-min resolution and Cui et al., (2024) assessed geostationary satellite nowcasting using deep learning models and optical flow while Li et al., (2025) introduced a transformer-based approach for GHI forecasting using geostationary satellite observations. These studies show the potential of satellite-based deep learning for short-term irradiance prediction.

Despite these advances, operational GHI nowcasting over India requires evaluation frameworks that align forecast lead times with data availability. Latency is a practical issue in satellite-based solar nowcasting; for example, Rodríguez-Benítez et al., (2021) evaluated the procedures for improving the temporal resolution and latency of satellite-imagery-derived solar nowcasts. In the Indian context, previous applications of INSAT observations to solar irradiance have mainly focused on retrieval, validation, and resource assessment. Kamath and Srinivasan (2020) derived and validated half-hourly GHI at approximately 4-km resolution from INSAT-3D visible-channel observations against measurements from 19 ground stations across India, while Masoom et al., (2020) evaluated remote-sensing-based solar energy estimates over Indian urban regions. These INSAT-based studies provide an important foundation, but they were not designed to forecast future spatially continuous GHI fields from multi-year INSAT/MOSDAC image sequences under an operational, latency-aware evaluation framework.

This study addresses this gap by developing a latency-aware, physically consistent ConvLSTM framework for 15-min GHI nowcasting over Gujarat, Maharashtra, Madhya Pradesh, and Chhattisgarh. The framework uses INSAT/MOSDAC observations from January 2020 to October 2025, including visible reflectance, thermal-infrared brightness temperature, water-vapour observations, cloud mask, satellite-derived GHI, and solar geometry information. The preceding 4 h of observations, comprising 16 frames at 15-min intervals, are used to predict 12 future clear-sky-index ($k^*$) fields from 15 to 180 min. Forecast GHI is then reconstructed from the predicted $k^*$ fields using the corresponding future Haurwitz clear-sky irradiance. Because the evaluated data workflow includes an approximate one-hour satellite-availability delay, the primary latency-aware assessment focuses on the 75–180 min forecast horizon. The model is evaluated against latency-adjusted GFS, conventional persistence, and smart persistence using full-domain gridded metrics, lead-wise skill, seasonal and time-of-day performance diagnostics, nearest-grid-cell assessment at 236 solar-site locations, and spatial and temporal case studies. Within this framework, the study assesses whether physically consistent satellite-based deep learning can provide skillful short-range GHI nowcasts across cloud-variable solar-resource regions.

## 2. Study Area, Satellite Datasets, and Preprocessing

### *2.1 Study Area and Regional Nowcasting Domains*

The study was conducted over four regional nowcasting domains in western and central India: Gujarat, Maharashtra, Madhya Pradesh, and Chhattisgarh (Figure 1). These domains represent important solar-resource regions and span diverse atmospheric and cloud conditions, ranging from the semi-arid and coastal environments of western India to the seasonally cloud-variable regions of central India. This diversity provides a suitable testbed for evaluating satellite-based Global Horizontal Irradiance (GHI) nowcasting across different cloud-evolution regimes.

The dashed rectangles in Figure 1 indicate the gridded model domains used for the regional nowcasting models. Model training, prediction, and primary evaluation were performed over spatially continuous gridded satellite domains rather than being restricted to selected point locations. This full-domain design enables assessment over all valid daylight pixels across each region and supports evaluation of cloud evolution, cloud advection, and cloud-induced irradiance variability.

Solar-site coordinates were additionally used to examine how the gridded nowcasts translate to operationally relevant solar-energy locations. The study considered 138 solar-site locations in Gujarat, 33 in Maharashtra, 64 in Madhya Pradesh, and 1 in Chhattisgarh. For these locations, predicted GHI and INSAT-derived reference GHI were extracted from the nearest satellite/model grid cell corresponding to each site latitude and longitude. This assessment should therefore be interpreted as a nearest-grid-cell site-location assessment using INSAT-derived reference GHI, rather than as independent ground pyranometer validation.

In this study, four regional domains were selected to fully cover the solar-site distribution while retaining sufficient surrounding spatial context for learning and predicting cloud motion, as shown in Fig. 1. The Gujarat domain extends from 19.0° to 26.0°N in latitude and 67.0° to 75.5°E in longitude, with a grid size of 225 × 200 pixels. The Maharashtra domain spans 15.0° to 23.5°N in latitude and 71.5° to 81.5°E in longitude, with a grid size of 265 × 237 pixels. The Madhya Pradesh domain covers 20.0° to 28.0°N in latitude and 73.0° to 84.0°E in longitude, with a grid size of 291 × 231 pixels. The Chhattisgarh domain extends from 16.5° to 25.5°N in latitude and 79.5° to 84.0°E in longitude, with a grid size of 119 × 254 pixels (Supplementary Table S1).

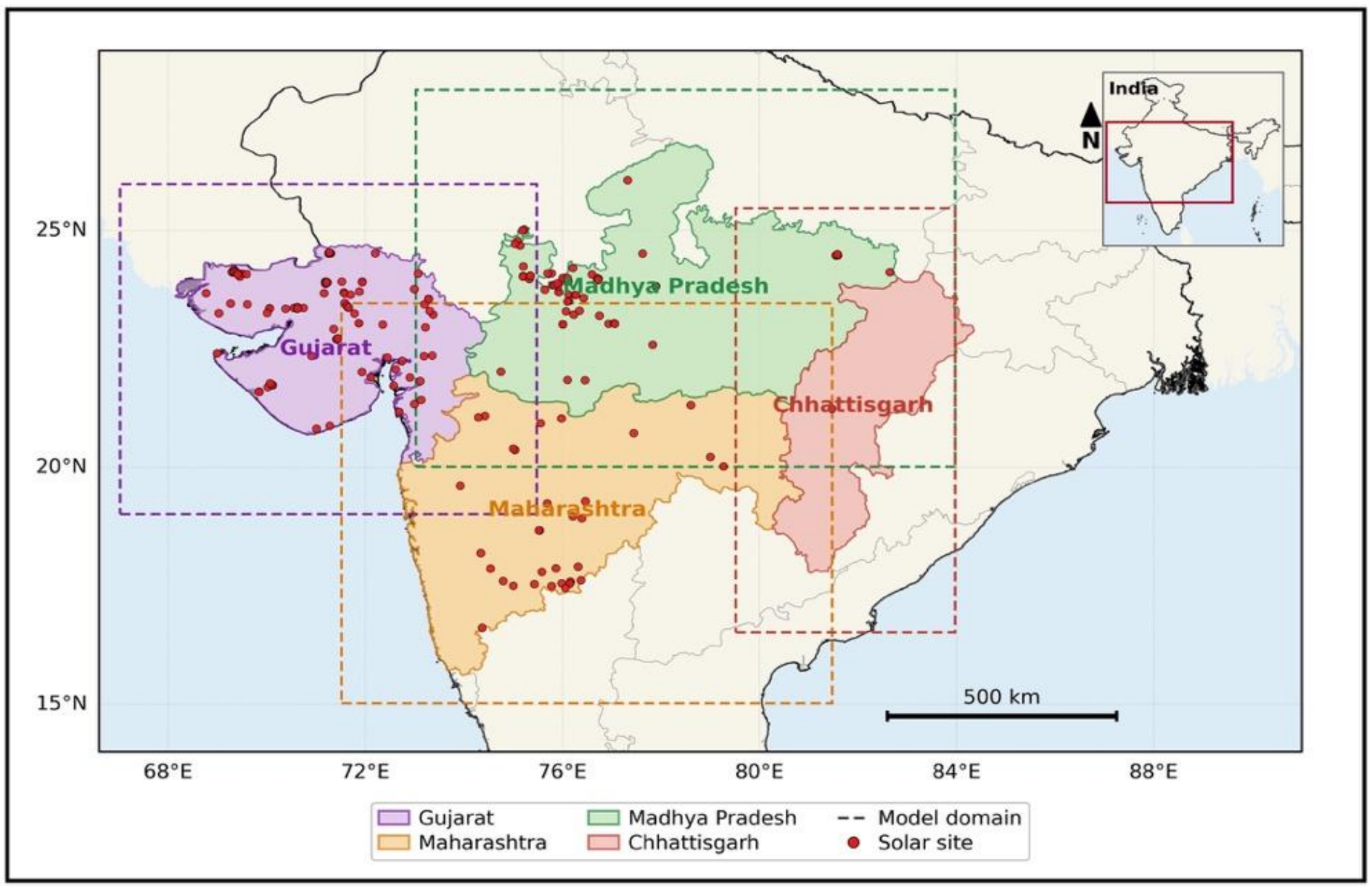

**Fig. 1. Study area and regional nowcasting domains over western and central India.** Shaded polygons indicate the four study regions, dashed rectangles show the gridded model domains, and red dots indicate solar-site locations used for nearest-grid-cell site-location assessment. The inset shows the location of the study area within India.

## *2.2 Satellite Datasets*

In this study, satellite observations were obtained from the Meteorological and Oceanographic Satellite Data Archival Center (MOSDAC, n.d.) at the Space Applications Center, Indian Space Research Organization (SAC/ISRO), Government of India. Data from INSAT-3D, INSAT-3DR, and INSAT-3DS were combined to construct a multi-year record spanning January 2020 to October 2025. All variables were processed on a common spatial grid with an approximate resolution of 4 km and a regular 15-min temporal interval.

Three MOSDAC product streams were used. Visible reflectance (IMG_VIS), thermal infrared brightness temperature (IMG_TIR1), and water vapour channel observations (IMG_WV) were obtained from the 3D/3DR/3DS (IMG_L1C_ASIA_MER) product. Cloud mask information (CMK) was obtained from the 3D/3DR/3DS (IMG_L2B_CMK) product. Satellite-derived GHI was obtained from the 3D/3DR/3DS (IMG_L2C_INS) product and used as the reference irradiance field for model training, validation, and evaluation. The Level-1C visible, thermal infrared, and water vapour channels provide information on cloud reflectance, cloud-top temperature, and atmospheric moisture, while the cloud mask product provides categorical information on cloud occurrence. Together, these satellite-derived predictors describe the evolving cloud and atmospheric conditions that control short-term GHI variability.

## *2.3 Data Preprocessing*

The INSAT-derived datasets were preprocessed to produce a temporally consistent and spatially aligned dataset suitable for deep-learning-based GHI nowcasting. Observations from INSAT-3D, INSAT-3DR, and INSAT-3DS were first merged to form a multi-year record spanning January 2020 to October 2025. Variables from the IMG_L1C_ASIA_MER, IMG_L2B_CMK, and IMG_L2C_INS products were matched according to acquisition times and combined into a common 15-min time series. The Level-2C Insolation (INS) product was adopted as the reference spatial grid. Variables available on different native grids were collocated to this grid so that visible, thermal infrared, water vapour, cloud mask, and GHI fields shared a common spatial domain. The cloud mask product was remapped to the INS grid using nearest-neighbor interpolation, preserving its categorical class structure. Solar zenith angle was computed independently using the PVlib Python library from grid-cell coordinates and observation timestamps (F. Holmgren et al., 2018).

To ensure temporal consistency, duplicate timestamps were removed, and the merged dataset was sorted chronologically. Missing observations due to satellite data gaps or acquisition inconsistencies were identified prior to sample generation. Short temporal gaps were interpolated to maintain a regular 15-min sequence, while samples affected by longer gaps were excluded from model training and evaluation. This approach preserved temporal continuity while limiting artificial smoothing of cloud evolution and irradiance variability.

Finally, the four regional nowcasting domains corresponding to Gujarat, Maharashtra, Madhya Pradesh, and Chhattisgarh were extracted from the spatially aligned INSAT grid. These regional subsets were used for physically consistent feature construction, including solar-geometry variables, daylight masks, illumination-corrected visible reflectance, Haurwitz clear-sky irradiance, clear-sky-index ($k^*$) fields, and cloud-mask encodings. The resulting feature fields were then used for sample generation, model training, prediction, and evaluation.

Predicted GHI and INSAT-derived reference GHI were additionally extracted at the nearest satellite/model grid cells corresponding to the solar-site coordinates for the site-location assessment.

## 3. Methodology

The methodology was designed to combine satellite-derived cloud information with a physically consistent irradiance representation. The workflow includes physically consistent feature construction, chronological data splitting and normalization, supervised spatiotemporal sample generation, ConvLSTM-based prediction of future clear-sky index fields, reconstruction of GHI from future clear-sky irradiance, and latency-aware evaluation against GFS, conventional persistence, and smart persistence.

The overall workflow of the proposed physically consistent nowcasting framework is shown in Figure 2. The framework begins with multi-channel INSAT/MOSDAC satellite inputs, followed by the construction of physically consistent features using solar geometry, clear-sky irradiance, clear-sky index transformation, illumination-corrected visible reflectance, robust normalization, and cloud-mask encoding. The processed variables are then converted into spatiotemporal input–output samples, where the previous 4 h of observations are used to predict the next 3 h at 15-min intervals. These samples are used to train a ConvLSTM-based sequence-to-sequence encoder–decoder model to predict future clear-sky-index fields. Finally, the predicted fields are reconstructed into GHI using the corresponding future clear-sky irradiance fields and evaluated under a latency-aware framework against GFS, conventional persistence, and smart persistence.

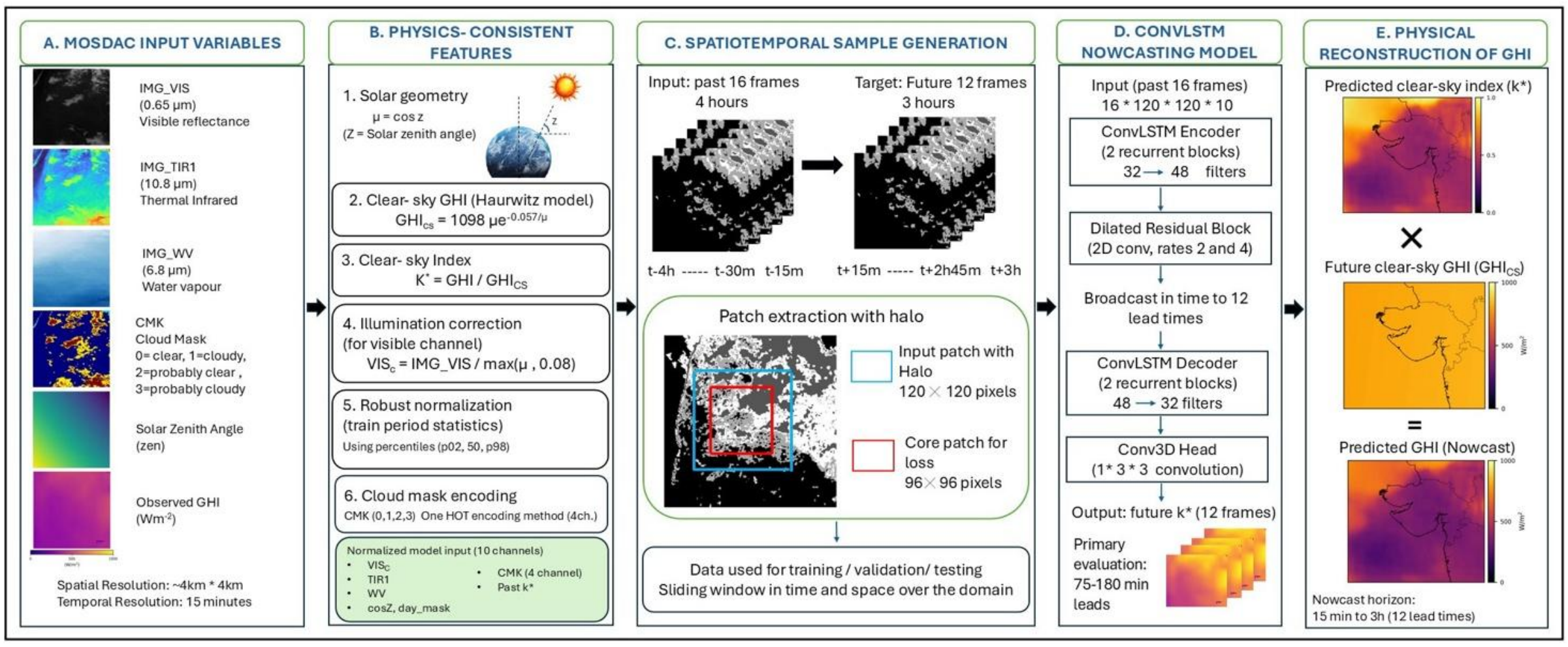

**Figure 2. Overall workflow of the latency-aware, physically consistent ConvLSTM framework for satellite-based GHI nowcasting**.

## *3.1 Construction of Physically Consistent Features*

The proposed framework separates the deterministic solar-geometry component of irradiance from cloud-induced variability. Instead of directly forecasting raw GHI, clear-sky irradiance ($GHI_{cs}$) was first estimated from solar geometry, and the INSAT-derived GHI was normalized by $GHI_{cs}$ to obtain the clear-sky index ($k^*$). The clear-sky index represents the fraction of clear-sky irradiance that reaches the surface under prevailing atmospheric and cloud conditions. The ConvLSTM model then learns future $k^*$ fields from historical satellite observations and solar-geometry-informed input features. During inference and evaluation, the predicted $k^*$ fields are converted back to GHI using the corresponding future $GHI_{cs}$ fields. This formulation reduces the dominance of the deterministic diurnal and seasonal solar cycle, allowing the model to focus more directly on cloud evolution and cloud-induced attenuation while preserving the physical dependence of surface irradiance on solar geometry.

### *3.1.1 Solar Geometry Features*

Solar zenith angle, denoted as $\theta_z$, was calculated for each grid cell and timestamp using the solar-position functions available in the pvlib Python library (Holmgren et al., 2018). The calculation used the latitude and longitude of each INSAT grid cell and the corresponding observation timestamp to estimate the solar position. The solar zenith angle represents the angle between the local vertical direction and the sun’s position in the sky. Smaller values of $\theta_z$ indicate a higher solar elevation while larger values indicate lower solar elevation. The cosine of the solar zenith angle was computed as:

$$cosZ = cos(\theta_z) \tag{1}$$

Since solar irradiance is negligible during nighttime and at very low solar-elevation conditions, a daylight mask was generated as:

$$\begin{gathered} daymask = 1, if cosZ \geq 0.08 \\ daymask = 0, if cosZ < 0.08 \end{gathered} \tag{2}$$

Equation (2) was used to exclude nighttime and near-horizon pixels from the loss computation and evaluation. Here, the threshold $cosZ = 0.08$ was used to exclude the nighttime and near-horizon periods, where GHI values are small and relative errors can become unstable. The daylight mask was used during model training and evaluation to exclude nighttime pixels from loss computation and performance assessment.

### ***3.1.2 Clear-Sky Irradiance***

Clear-sky irradiance represents the expected surface irradiance under cloud-free conditions and provides a physically meaningful reference for separating deterministic solar-geometry effects from cloud-induced attenuation. In this study, clear-sky global horizontal irradiance ($GHI_{cs}$) was estimated using the Haurwitz clear-sky formulation (Haurwitz, 1945).

To avoid numerical instability near sunrise and sunset, the cosine term was lower-bounded as:

$$\mu = max(cosZ, 0.08) \tag{3}$$

Then, Clear-sky GHI was estimated using the Haurwitz formulation:

$$GHI_{cs} = 1098 . \mu . exp\left(\frac{-0.057}{\mu}\right) \tag{4}$$

The $GHI_{cs}$ field from Eq. (4) was used both for clear-sky-index calculation and for reconstructing predicted GHI, where $\mu$ is the lower-bounded cosine of the solar zenith angle. The lower bound of 0.08 avoids numerical instability near sunrise and sunset and is consistent with the daylight mask definition. The resulting $GHI_{cs}$ field was used to normalize the INSAT-derived GHI and to reconstruct predicted GHI from the model-predicted clear-sky index. Non-daylight pixels were excluded from the loss computation and evaluation using the daylight mask.

### ***3.1.3 Clear-Sky Index***

The clear-sky index, denoted as, $k^*$ was calculated by normalizing the INSAT-derived GHI with the corresponding clear-sky irradiance:

$$k^* = \frac{GHI_{ref}}{GHI_{cs}} \tag{5}$$

Equation (5) transforms satellite-derived GHI into a normalized irradiance representation with reduced dependence on the deterministic solar cycle, where $GHI_{ref}$ is the INSAT-derived reference GHI and $GHI_{cs}$ is the corresponding clear-sky irradiance. The clear-sky index quantifies the fraction of clear-sky irradiance reaching the surface after cloud and atmospheric attenuation. Compared with raw GHI, $k^*$ has a reduced dependence on the deterministic diurnal and seasonal solar cycles, making it a more suitable target for spatiotemporal learning.

In this study, $k^*$ was restricted to the range 0–1.4 to remove physically unrealistic negative values and extreme outliers while retaining the possibility of irradiance enhancement above clear-sky estimates under broken-cloud or cloud-edge conditions. This constraint also reduces the influence of retrieval noise, low-sun-angle uncertainty, and occasional mismatch between satellite-derived GHI and the simplified clear-sky model during model training.

The ConvLSTM model predicts future $k^*$ fields, which are converted back to GHI using the corresponding future clear-sky irradiance:

$$GHI_{pred}(t + \tau, i, j) = {k^*}_{pred}(t + \tau, i, j) \times GHI_{cs}(t + \tau, i, j) \quad (6)$$

Equation (6) ensures that the final GHI prediction is reconstructed using the corresponding future clear-sky irradiance at each forecast valid time, where $t + \tau$ denotes the forecast valid time, $\tau$ is the forecast lead time, and $(i, j)$ denotes the grid cell.

The physical motivation for using satellite-derived cloud and atmospheric variables together with clear-sky-index learning is illustrated in Figure 3 for a representative timestamp over the Gujarat domain. Regions with enhanced visible reflectance, colder thermal infrared brightness temperatures, and cloud-mask-identified cloudy pixels generally correspond to lower INSAT-derived GHI and lower $k^*$ values. In contrast, relatively cloud free regions show higher GHI and larger $k^*$ values. This spatial consistency demonstrates that the selected satellite predictors contain physically relevant information on cloud induced attenuation of surface irradiance, while the clear-sky index provides a normalized representation of this attenuation.

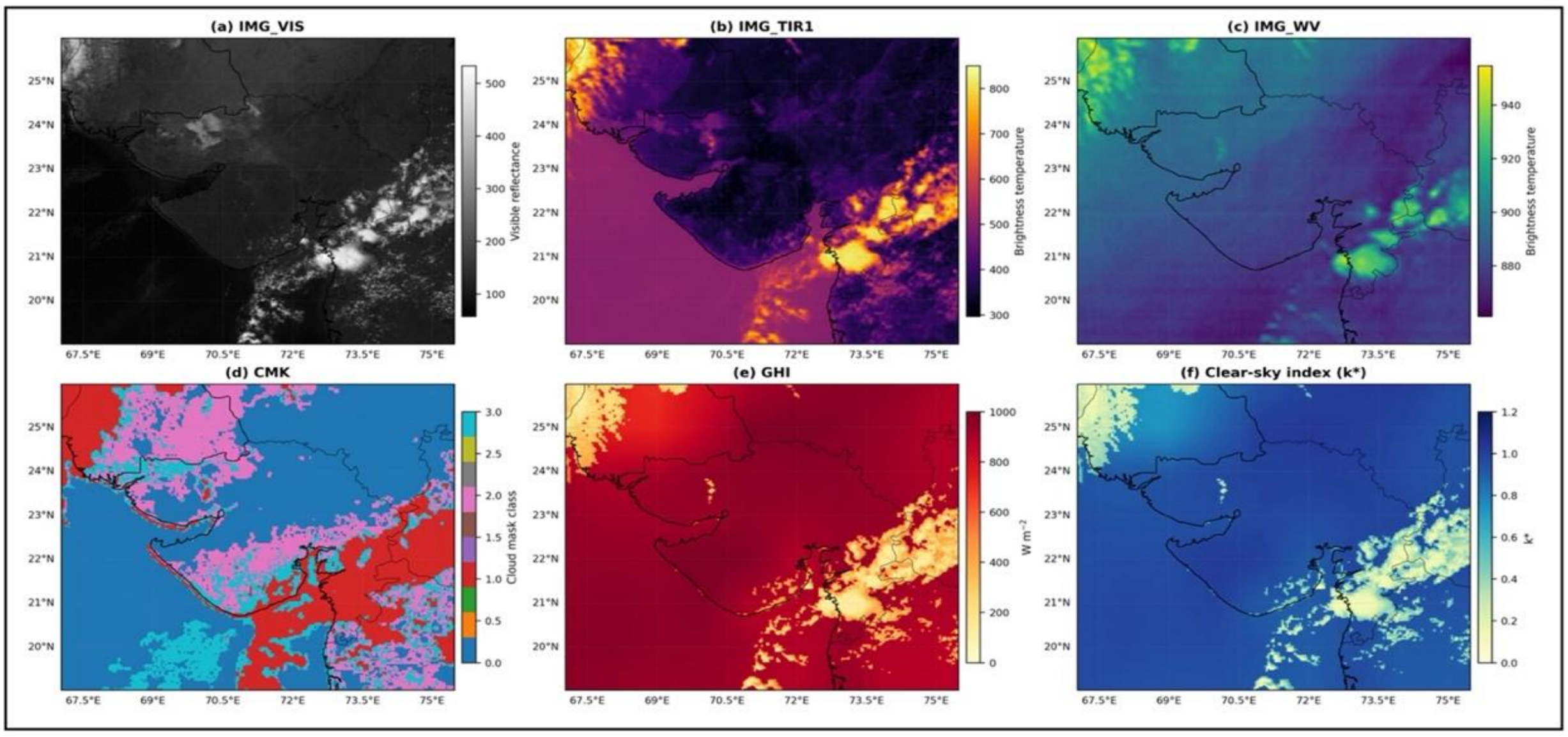

**Figure 3. Representative example of satellite-derived cloud properties and surface irradiance over the Gujarat domain on 18 April 2023 at 08:15 UTC.** Panels show (a) visible reflectance, (b) thermal infrared brightness temperature, (c) water vapour brightness temperature, (d) cloud mask class, (e) INSAT-derived GHI, and (f) clear-sky index $k^*$.

### *3.2 Data Split and Normalization*

To ensure unbiased model development and evaluation, the dataset was partitioned chronologically into training, validation, and independent testing periods. This chronological split was used to preserve the time-dependent structure of the satellite record and to prevent information leakage from future observations into model training. The training period extended from 1 January 2020 to 31 December 2023 and was used for model fitting and for estimating normalization statistics. The validation period extended from 1 January 2024 to 31 August 2024 and was used for model monitoring and configuration selection. The independent testing period spanned 1 September 2024 to 31 October 2025 and was used only for the final performance evaluation.

Prior to normalization, the visible channel was corrected for solar-illumination effects using the cosine of the solar zenith angle:

$$VIS_c = \frac{VIS}{max(cosZ, 0.08)} \tag{7}$$

Pixels corresponding to nighttime or near-horizon conditions, where $cos\ Z < 0.08$, were assigned a value of zero. This correction reduces the dependence of visible reflectance on solar illumination geometry and improves the consistency of cloud-reflectance information across different times of day.

The corrected visible reflectance $(VIS_c)$, thermal infrared brightness temperature $(IMG_TIR1)$, and water-vapour observations $(IMG_WV)$ were normalized using robust statistics computed exclusively from daylight pixels within the training period:

$$X_{norm} = \frac{X - P_{50}}{P_{98} - P_{02}} \tag{8}$$

where $X$ represents the variable being normalized, and $P_{02}$, $P_{50}$, and $P_{98}$ are the 2nd percentile, median, and $98^{th}$ percentile of the corresponding variable computed from the training data, respectively. The same training-period normalization statistics were then applied to the validation and independent testing datasets. This ensured that no information from the validation or testing periods were used during normalization. All normalized continuous satellite features were clipped to the range -5 to 5 to limit the influence of extreme values and retrieval noise. The one-hot cloud mask channels and the binary daylight mask were not robust-normalized because they represent categorical and binary information, respectively. The solar-geometry feature $cosZ$ and the clear-sky-index field $\mathrm{k}^*$ were retained in their physically meaningful ranges after masking and clipping, as described in Section 3.1.

### ***3.3 Sample Generation***

The normalized dataset was transformed into supervised learning samples using a sliding-window approach. For each sample, a sequence of 16 historical time steps, corresponding to 4 hours at 15-min intervals, was used as model input. The prediction target comprised the next 12 time steps**,** corresponding to a 3-hour forecast horizon. The sliding window was advanced by 4 time steps**,** corresponding to a 1-hour temporal stride, to reduce redundancy among highly overlapping samples while retaining sufficient temporal coverage for model training.

Samples were generated independently during the training, validation, and testing periods, ensuring that no input-output sequence crossed the boundaries between data subsets. Samples were generated only from temporally regular 15-min sequences after duplicate timestamps, short gaps, and unresolved missing frames were handled during preprocessing. This ensured that each input-output pair contained a consistent 16-step historical input sequence and 12-step future clear-sky-index target sequence.

To capture cloud evolution while maintaining computational feasibility, each regional domain was divided into spatial patches. Each patch consisted of a $96 \times 96$-pixel core region surrounded by a 12-pixel halo on all sides, resulting in a final input patch size of $120 \times 120$ pixels**.** The halo provides additional spatial context for cloud motion and helps reduce boundary effects during ConvLSTM processing. Loss computation and evaluation of the model were performed only over the central $96 \times 96$ core region, while the surrounding halo was used as just a contextual input.

Each input frame contained 10 channels: three normalized satellite channels, namely $\mathrm{VIS}_n$**,** $\mathrm{TIR1}_n$, and $\mathrm{WV}_n$; two solar-geometry channels, cosZ and daymask; four one-hot cloud-mask channels, CMK0**,** CMK1**,** CMK2, and CMK3; and the previous clear-sky-index field $k^*$. The target variable was the future clear-sky index for the next 12 forecast lead times. Future daylight masks and clear-sky irradiance fields were retained separately to support the computation of daylight-masked losses and the reconstruction of predicted GHI during evaluation.

## ***3.4 Model Architecture***

Using the supervised input–output samples generated in Section 3.3, a ConvLSTM-based sequence-to-sequence encoder–decoder architecture was developed to forecast future clear-sky-index ($k^*$) fields from historical satellite and physically consistent input features. Each sample provides a 4-hour historical sequence of multispectral satellite observations, cloud-mask encodings, solar-geometry variables, daylight masks, and previous clear-sky-index fields as input. The model predicts the corresponding 3-hour future sequence of $k^*$ fields at 15-min intervals.

ConvLSTM networks replace the fully connected operations of conventional LSTM networks with convolutional operations, allowing temporal evolution to be learned while preserving spatial structure. This property is useful for GHI nowcasting because cloud movement, cloud development, dissipation, and cloud-induced irradiance variability exhibit strong spatiotemporal dependence. In the proposed architecture, the encoder processes the previous 16 input frames and extracts spatiotemporal cloud–irradiance features. The encoded representation is then used by the decoder to generate the 12 future lead times, and a final Conv3D layer produces the predicted future $k^*$ sequence. The predicted $k^*$ fields are subsequently converted to GHI using the corresponding future clear-sky irradiance fields during evaluation. The model configuration is summarized in Supplementary Table S2.

The architecture defines the mapping from historical satellite and solar-geometry-informed inputs to future clear-sky-index fields. The following section describes the training strategy, including the loss function, optimization procedure, and daylight masking used to focus learning on physically meaningful irradiance conditions.

### ***3.5 Model Training***

The proposed model is trained to predict future clear-sky-index $(k^*)$ fields for the following three hours, rather than predicting GHI directly. During training, the predicted $k^*$ fields were converted to reconstructed GHI using the corresponding future clear-sky irradiance fields. This allowed the loss function to penalize errors in both the clear-sky-index space and in physical irradiance units.

Training was performed separately for each regional nowcasting domain using a mini-batch optimization with the AdamW optimizer (Loshchilov and Hutter, 2019). The initial learning rate was $10^{-4}$, the weight decay was $10^{-5}$, the batch size was 16, and the maximum number of training epochs was 100. Model convergence was monitored using the validation dataset. Early stopping with a patience of four epochs was used to reduce overfitting, and the model checkpoint with the lowest validation loss was retained. The learning rate was reduced by a factor of 0.5 when validation performance did not improve for three epochs, with a minimum learning rate of $10^{-6}$.

To focus model learning on physically meaningful irradiance conditions, loss computation was restricted to valid daylight pixels using the future daylight mask. Nighttime and near-horizon pixels were excluded. Although each input patch had a size of $120 \times 120$ pixels, the loss was computed only over the central $96 \times 96$ core region after removing the 12-pixel halo on each side. The halo, therefore, provided a surrounding spatial context for cloud motion, but it was not included directly in the loss computation.

The training objective was also made latency aware. Because INSAT/MOSDAC data availability and processing introduce an approximate 1-hour delay, the first four forecast lead times, corresponding to 15–60 min, were assigned a weight of zero in the loss. Lead times from 75 to 180 min were assigned equal weight:

$$w_{\tau} = [0,0,0,0,1,1,1,1,1,1,1,1] \tag{9}$$

Thus, the model generated predictions for all 12 lead times to maintain a continuous 3-hour forecast sequence, but optimization focused on the operationally usable 75–180 min horizon.

The model was trained using a daylight-masked, lead-weighted hybrid MAE loss. The clear-sky-index MAE was computed as:

$$MAE_{k*} = \frac{\sum_{\tau=1}^{12} w_{\tau} \sum_{i,j} M_{\tau,i,j} \left| k^{*}_{pred,\tau,i,j} - k^{*}_{ref,\tau,i,j} \right|}{\sum_{\tau=1}^{12} w_{\tau} \sum_{i,j} M_{\tau,i,j}} \tag{10}$$

The reconstructed-GHI MAE was computed as:

$$MAE_{GHI} = \frac{\sum_{\tau=1}^{12} w_{\tau} \sum_{i,j} M_{\tau,i,j} \left| GHI_{pred,\tau,i,j} - GHI_{ref,\tau,i,j} \right|}{\sum_{\tau=1}^{12} w_{\tau} \sum_{i,j} M_{\tau,i,j}} \tag{11}$$

The final training loss was defined as:

$$Loss = \alpha_k MAE_{k^*} + (1 - \alpha_k) \frac{MAE_{GHI}}{GHI_{scale}} \tag{12}$$

where $\tau$ denotes the forecast lead step, $(j)$ denotes the spatial grid-cell location, $M_{\tau,i,j}$ is the daylight mask, and $w_{\tau}$ is the lead-time weight. In the final configuration, the weighting coefficient $\alpha_k$ was selected empirically through trial and error on the validation dataset. Several candidate values were evaluated and $\alpha_k = 0.3$ was adopted for the final model configuration based on the resulting validation performance.

The scaling term $GHI_{scale}$ was estimated from the training data as the $90^{th}$ percentile of absolute daylight reference GHI values over the cropped $96 \times 96$ core region, with a lower bound of $50\ W\ m^{-2}$:

$$GHI_{scale} = max\left(P90\left(\left|GHI_{ref,daylight}\right|\right), 50\ W\ m^{-2}\right) \tag{13}$$

This scaling reduced the magnitude imbalance between the clear-sky-index MAE and reconstructed-GHI MAE terms in the hybrid loss.

### ***3.6 Baseline and Reference Forecasting Methods***

The proposed latency-aware, physically consistent ConvLSTM nowcasting framework was evaluated against two persistence-based baselines and one operational numerical weather prediction reference: conventional persistence, smart persistence, and latency-adjusted GFS. Persistence-based methods are widely used as reference forecasts in solar irradiance forecasting because they provide simple but strong benchmarks, particularly at short lead times. Including both conventional and smart persistence allows model performance to be assessed against a purely irradiance-based reference and a solar-geometry-aware reference that accounts for deterministic changes in clear-sky irradiance (Chu et al., 2021; Diagne et al., 2013; Inman et al., 2013). These reviews discuss solar forecasting methods, including persistence baselines and NWP-based approaches.

The conventional persistence baseline assumes that the most recent INSAT-derived reference GHI remains unchanged throughout the forecast horizon. Therefore, the persistence forecast at lead time $\tau$ was defined as:

$$GHI_{pers}(t+\tau,i,j) = GHI_{ref}(t,i,j) \tag{14}$$

where $GHI_{ref}(t, i, j)$ is the INSAT-derived reference GHI at the forecast initialization time $t$ and grid cell (i, j).

The smart persistence baseline accounts for deterministic changes in solar position by assuming that the clear-sky index at initialization remains constant throughout the forecast period. First, the initialization-time clear-sky index was calculated as:

$$k^{*}_{t,i,j} = \frac{GHI_{ref}(t,i,j)}{GHI_{cs}(t,i,j)} \tag{15}$$

The smart-persistence GHI forecast was then reconstructed using the future clear-sky irradiance:

$$GHI_{sp}(t+\tau,i,j) = k^{*}_{t,i,j} \times GHI_{cs}(t+\tau,i,j) \tag{16}$$

where $GHI_{cs}(t+\tau,i,j)$ is the clear-sky irradiance at the forecast valid time. Thus, smart persistence preserves the current cloud-induced attenuation state while allowing GHI to vary with the deterministic changes in solar geometry.

In addition to the persistence-based baselines, the proposed nowcast was evaluated against the Global Forecast System (GFS) as an operational numerical weather prediction reference. GFS is an NCEP global numerical weather prediction system, and the operational 0.25° GFS product is produced four times daily at 0000, 0600, 1200, and 1800 UTC (National Centers for Environmental Prediction, n.d.). A direct comparison using only the nearest forecast valid time may therefore be operationally incomplete, because a newer GFS cycle may not have been available at the actual nowcast decision time. Official NOAA/NCEP sources describe GFS as an NCEP global model and document the 0.25° product and four daily cycles.

To ensure an operationally consistent comparison, a latency-adjusted GFS selection protocol was implemented in this study. For each nowcast initialization time $t$, the operational decision time was defined as:

$$t_{decision} = t + L_{INSAT} \tag{17}$$

where $L_{INSAT} = 60$min represents the approximate INSAT/MOSDAC data availability and processing latency. A GFS cycle initialized at $t_{GFS}$ was considered available only if:

$$t_{GFS} + L_{GFS} \leq t_{decision} \tag{18}$$

where $L_{GFS}$ represents the assumed GFS model runtime, post-processing, and dissemination delay. In this study, $L_{GFS}$ was set to 4 h based on the differences between the timing of availability on the web portal and initial condition timing. This criterion prevents the use of a later GFS cycle that would not have been available in real time. Hourly GFS surface downward shortwave radiation forecasts were then interpolated to the 15-min nowcast valid times for comparison with the proposed nowcast and persistence-based baselines.

Forecast skill was assessed relative to conventional persistence, smart persistence, and latency-adjusted GFS. Smart persistence was used as the primary persistence-based benchmark, while latency-adjusted GFS was used as the operational NWP reference for assessing the added value of satellite-based nowcasting under realistic data-availability constraints.

### ***3.7 Evaluation Metrics***

During the evaluation, the predicted $k^*$ fields were transformed back to GHI using the corresponding future clear-sky irradiance fields. All metrics were computed using the reconstructed predicted GHI and the INSAT-derived reference GHI. For the full-domain evaluation, metrics were calculated over the valid daylight pixels within the central $96 \times 96$ core region after removing the 12-pixel halo. Metrics were first computed over the valid daylight samples within each regional nowcasting domain and then summarized across the gridded domains.

Predictions were also sampled at the nearest satellite/model grid cells corresponding to the solar-site coordinates. Because the reference data are INSAT/MOSDAC L2C INS satellite-derived GHI fields, the site-location assessment represents a nearest-grid-cell comparison with the satellite-derived reference product rather than an independent ground-observation validation.

Model performance was quantified using mean absolute error, root-mean-square error, normalized MAE, normalized RMSE, bias, correlation, $R^2$, and forecast skill. RMSE was used only as an evaluation metric and was not used as the training loss. Bias was used to assess the model’s overall tendency to overestimate or underestimate the INSAT-derived reference GHI. Normalized MAE and normalized RMSE were computed by dividing MAE and RMSE by the mean INSAT-derived reference GHI over the same valid daylight samples.

Forecast skill was calculated as the percentage reduction in error relative to a baseline forecast:

$$Skill = 100 \times \frac{E_{baseline} - E_{model}}{E_{baseline}} \tag{19}$$

where E represents either MAE or RMSE. In this study, skill was computed relative to the latency-adjusted GFS, smart persistence, and conventional persistence. The latency-adjusted GFS comparison was used to assess the performance against an operational numerical weather prediction forecast available at the same decision time, while smart persistence served as the primary persistence-based reference. Positive skill indicates lower error for the proposed nowcasting model relative to the corresponding baseline. The mathematical definitions of the remaining evaluation metrics are provided in the Supplementary text S1.

The primary latency-adjusted evaluation horizon was 75 to 180 min, corresponding to forecast steps 5 to 12 at 15-min intervals. This horizon accounts for the approximate one-hour latency associated with the INSAT/MOSDAC data availability and processing. Lead-wise metrics were also computed over the full 15 to 180 min forecast horizons to show how errors evolved with the forecast lead times.

# 4. Results and Discussion

The performance of the proposed physically consistent nowcasting framework was evaluated over the four regional domains using the reconstructed GHI obtained from the predicted clear-sky index and future clear-sky irradiance. The primary evaluation focuses on the latency-adjusted 75 to 180 min forecast horizons, corresponding to forecast steps 5 to 12. The model was compared with the latency-adjusted GFS, smart persistence, and conventional persistence (Cui et al., 2024; Diagne et al., 2013; Gallo et al., 2022; Hategan et al., 2023; Inman et al., 2013; National Centers for Environmental Prediction). Results are presented using lead-wise gridded-domain metrics, regional performance summaries, forecast skills relative to reference methods, solar-site-location assessment, seasonal–diurnal diagnostics, and representative temporal and spatial case studies.

## *4.1 Lead-wise gridded-domain performance*

Figure 4 shows the lead-wise normalized errors of the proposed nowcast, latency-adjusted GFS, smart persistence, and conventional persistence over the operational 75 to 180 min forecast horizons. The evaluation was performed over the valid daylight pixels in the gridded regional domains using the central core region after removing the halo. Across all the lead times, the proposed model produced the lowest normalized errors among the four methods.

For nMAE, the nowcast model values remained in the range of about 15–22% of mean daylight GHI across the 75 to 180 min horizon. In comparison, latency-adjusted GFS remained around 43–48%, smart persistence increased from about 25% at 75 min to about 45% at 180 min, and conventional persistence increased from about 41% to about 76% over the same horizon. A similar pattern is seen for nRMSE. Nowcast nRMSE remained at about 26–36%, latency-adjusted GFS stayed within about 55–62%, smart persistence increased from about 39% to ~69%, and conventional persistence increased from ~51% to ~94%.

The comparison with the persistence-based methods shows that the proposed nowcast adds predictive information beyond the initialization-time irradiance state. Conventional persistence keeps the latest GHI unchanged, while smart persistence accounts for the deterministic change in solar position through the clear-sky index. However, neither baseline explicitly predicts cloud formation, advection, dissipation, or changes in cloud optical properties after initialization. The lower nowcast errors across all the evaluated lead times indicate that the model learns useful short-range cloud-evolution information from the preceding 4 h of multispectral INSAT observations. The comparison with the latency-adjusted GFS further shows the value of frequently updated satellite-based nowcasting at the sub-hourly to a few-hours horizon. Although GFS provides physically based surface-radiation forecasts, its fixed initialization cycles, runtime, dissemination delay, and coarser spatial and temporal resolution can limit its responsiveness to local cloud variability at these lead times. The consistently lower nowcast nMAE and nRMSE indicate that the satellite-based model provides more accurate gridded GHI nowcasts than the availability-matched GFS reference over the 75–180 min operational horizon.

Overall, Figure 4 demonstrates that the proposed nowcast framework reduces the normalized errors relative to conventional persistence, smart persistence, and latency-adjusted GFS throughout the latency-aware forecast horizons. The proposed nowcast achieved an overall nRMSE of 30.4%, compared with ~57.5% for the latency-adjusted GFS forecast. Thus, the nowcast error was nearly half that of GFS, representing a 47.1% reduction in RMSE. These results show that the recent INSAT-observed cloud evolution provides additional short-range predictive skill beyond the persistence-based assumptions and an availability-matched NWP forecast.

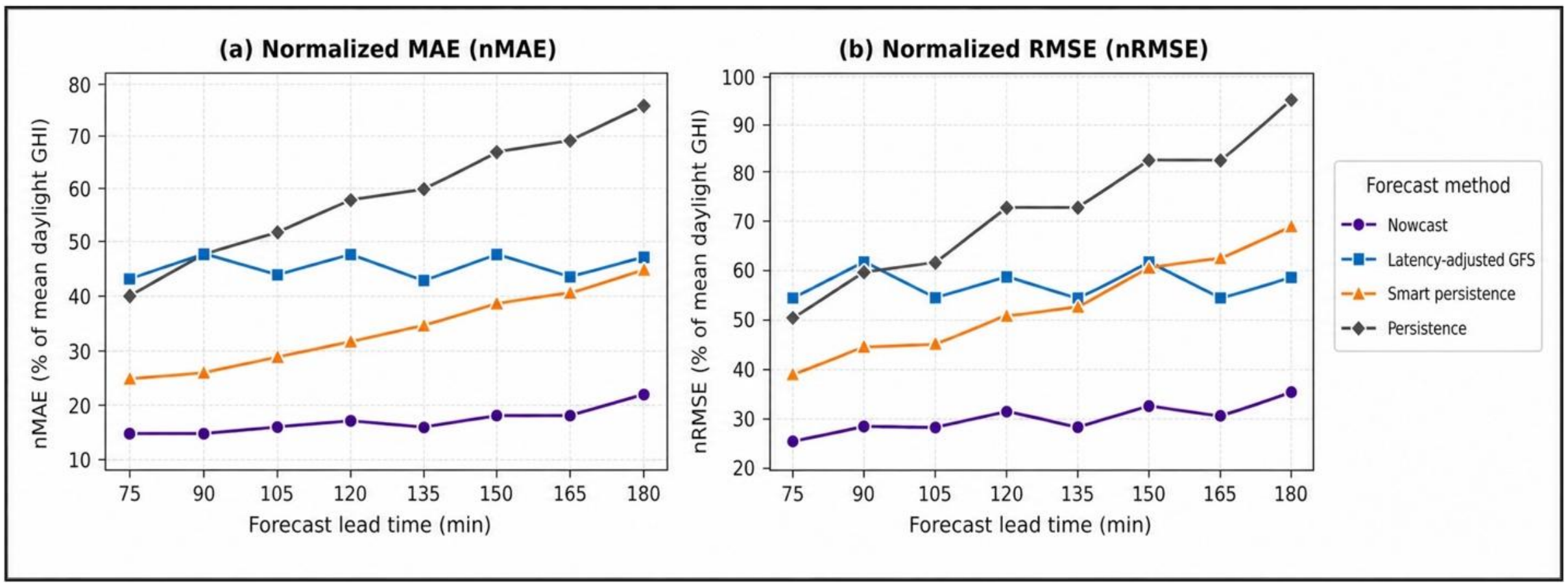

**Figure 4. Lead-wise normalized error comparisons over the latency-adjusted operational forecast horizons.** Panel (a) shows normalized mean absolute error (nMAE), and panel (b) shows normalized root-mean-square error (nRMSE) for the proposed nowcast, latency-adjusted GFS, smart persistence, and conventional persistence over the 75 to 180 min horizons.

## *4.2 Regional forecast skills relative to latency-adjusted GFS*

The proposed nowcast showed consistently positive forecast skill relative to the latency-adjusted GFS across all four regional domains and throughout the 75 to 180 min operational forecast horizons (Supplementary Figure S1). Averaged across regions and forecast leads, the model achieved an MAE skill of 61.1% and an RMSE skill of 47.3%. MAE skill ranged from 49.5% to 72.0%, while RMSE skill ranged from 33.7% to 55.3%. No region or forecast lead showed negative skill, demonstrating that the proposed nowcasting framework consistently reduced forecast errors relative to the availability-matched GFS forecasts.

These results indicate that recent multispectral INSAT observations provide short-range predictive information on cloud-induced irradiance variability that is not fully captured by the latest operationally available GFS forecasts. The consistently positive skills across regions support the use of the proposed framework for short-range solar-power applications within the practical 75 to180 min decision windows.

### *4.3 skill assessment at Solar site locations*

Table 1 evaluates how the gridded nowcasts translate to predictions at site locations by extracting predicted GHI, latency-adjusted GFS, smart persistence, and INSAT-derived reference GHI from the nearest satellite/model grid cell corresponding to each solar-site coordinate. This assessment remains a nearest grid-cell comparison against the INSAT-derived reference product, not an independent ground observation validation.

Across the 236 solar sites, the proposed nowcasting framework achieved an overall MAE of 82.6 $Wm^{-2}$ and an RMSE of 139.9 $Wm^{-2}$, against a mean daylight GHI of 481.6 $Wm^{-2}$. This corresponds to an nMAE of 17.2% and nRMSE of 29.0%. The overall bias was small (-4.6 $Wm^{-2}$), while the correlation coefficient R and $R^2$ were 0.90 and 0.816, respectively.

Table 1. Site location level assessment of nowcasting RMSE over the latency-adjusted 75 to 180 min forecast horizons. Metrics were computed by pooling the valid daylight samples across forecast lead times of 75 min to 180 min at 15 min intervals and at the nearest satellite/model grid cells corresponding to each solar site coordinate.

| Regional model | Number of Solar-site | Mean GHI ($W\ m^{-2}$) | Nowcast RMSE ($W\ m^{-2}$) | Nowcast nRMSE (%) | Nowcast $R^2$ | GFS RMSE ($W\ m^{-2}$) | Smart persistence RMSE ($W\ m^{-2}$) | RMSE skill vs GFS (%) | RMSE skill vs smart persistence (%) |
| --- | --- | --- | --- | --- | --- | --- | --- | --- | --- |
| Gujarat | 138 | 488.8 | 135.1 | 27.6 | 0.829 | 258.2 | 265.9 | 47.7 | 49.2 |
| Maharashtra | 33 | 470.5 | 158.1 | 33.6 | 0.761 | 277.1 | 268.0 | 43.0 | 41.0 |
| Madhya Pradesh | 64 | 469.2 | 139.7 | 29.8 | 0.818 | 273.1 | 250.5 | 48.9 | 44.2 |
| Chhattisgarh | 1 | 474.8 | 144.6 | 30.5 | 0.801 | 278.2 | 247.2 | 48.0 | 41.5 |
| Overall | 236 | 481.6 | 139.9 | 29.0 | 0.816 | 264.6 | 262.8 | 47.1 | 46.8 |

The proposed nowcast outperformed both reference forecasts at site locations. Relative to latency-adjusted GFS, MAE and RMSE were reduced by 60.0% and 47.1%, respectively. Relative to smart persistence, MAE and RMSE were reduced by 49.7% and 46.8%, respectively. These results show that recent INSAT-observed cloud evolution provides additional short-range predictive skill beyond both availability-matched NWP and persistence-based assumptions. Regional results show positive skills across all four domains. Gujarat showed the lowest normalized error, with an nRMSE of 27.6%, while Maharashtra showed the highest nRMSE of 33.6%. Madhya Pradesh and Chhattisgarh also showed positive skill against both reference forecasts. The Chhattisgarh result should be interpreted cautiously because only one solar site coordinate was available.

Figure 5 shows the spatial distribution of site-level RMSE skill across the solar site locations. Panel (a) shows skill relative to smart persistence, and Panel (b) shows skill relative to latency-adjusted GFS. Bubble size indicates installed capacity only as visual context; the main interpretation is the color-coded site-level nowcasting skill. Overall, the site-location assessment supports the gridded-domain results and confirms that the proposed framework remains skillful at solar energy site locations over the operational 75 to 180 min horizons.

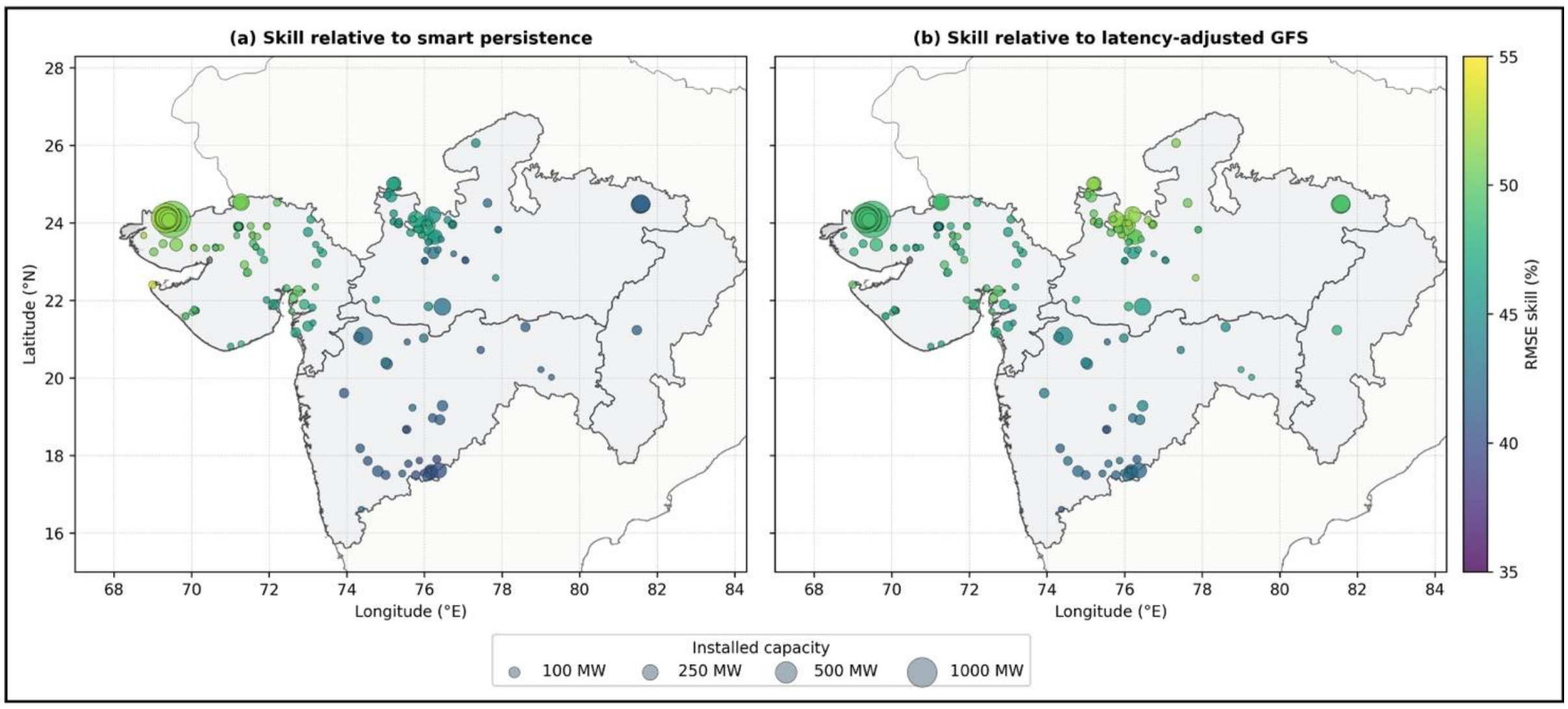

**Figure 5. Spatial distribution of site-level nowcasting RMSE over the latency-adjusted 75 to 180 min forecast horizons.** Bubble color indicates site-level RMSE skill of the proposed nowcasting framework relative to (a) smart persistence and (b) latency-adjusted GFS. Bubble size indicates installed solar capacity for visual context.

### *4.4 Seasonal and time-of-day performance*

Model performance was further evaluated across different seasons and times of day to assess its robustness under varying irradiance and cloud conditions. Seasonal performance over the latency-adjusted 75 to 180 min forecast horizons is summarized in Supplementary Table S3. The lowest forecast errors occurred during winter, with an nRMSE of 16.4% and an $R^2$ of 0.915. Pre-monsoon and post-monsoon conditions also showed relatively low errors, with nRMSE values of 24.6% and 23.1%, respectively. The monsoon season was the most challenging, with an nRMSE of 46.3% and an $R^2$ of 0.685, consistent with the greater short-term variability associated with evolving and spatially heterogeneous cloud conditions. Nevertheless, nowcasts remained skillful during the monsoon season, reducing RMSE by 36.6% relative to latency-adjusted GFS and by 31.1% relative to smart persistence. The corresponding seasonal mean diurnal cycles of the INSAT-derived reference and nowcast GHI at the 120-min forecast lead are shown in Supplementary Figure S2.

Time-of-day performances at forecast valid times of 08:00, 12:00, and 16:00 IST are presented in Supplementary Table S4. At 08:00 IST, the model had the lowest absolute RMSE of 93.1 W $m^{-2}$, although the corresponding nRMSE was 44.7% due to the relatively low mean GHI at that time. At 12:00 IST, the absolute RMSE increased to 189.4 W $m^{-2}$; however, the substantially higher mean irradiance resulted in the lowest nRMSE of 26.3%. At 16:00 IST, the model achieved an RMSE of 109.5 W $m^{-2}$ and an nRMSE of 30.2%. The nowcasts maintained positive RMSE relative to both latency-adjusted GFS and smart persistence at all three evaluated times, demonstrating added predictive value across morning, midday, and afternoon conditions.

## ***4.5 Time-series Case Studies at Solar-site Locations***

While the domain-wise and solar site metrics provide the main quantitative assessment, time-series examples are useful for examining how the proposed nowcast represents the daily GHI evolution at individual solar sites. The cases in Figure 6 were selected from the test period to represent four irradiance regimes: low/cloudy, low-to-mid GHI, high irradiance, and rapidly fluctuating conditions. These regimes provide examples of both smooth daytime irradiance evolution and cloud-driven variability across the four regional domains.

Figure 6 compares INSAT-derived reference GHI, the proposed nowcast, latency-adjusted GFS, and smart persistence at the 120-min forecast lead. Each row corresponds to a regional domain—Gujarat, Maharashtra, Madhya Pradesh, or Chhattisgarh—and each column corresponds to an irradiance regime. The inset values show case-wise MAE over the plotted daytime period, allowing direct comparison between the proposed nowcast, latency-adjusted GFS, and smart persistence. For high-irradiance cases, the proposed nowcast follows the timing and magnitude of the daytime GHI peak. In the low/cloudy and rapidly fluctuating cases, errors are higher because short-term cloud motion, cloud growth or dissipation, and cloud-edge effects are more difficult to predict. However, the proposed nowcast generally remains closer to the INSAT-derived reference GHI than the latency-adjusted GFS and smart persistence. GFS often exhibits timing differences, whereas smart persistence can deviate when irradiance changes rapidly after initialization.

These examples show how the proposed nowcasting framework behaves under representative irradiance regimes at solar-site locations and support the statistical finding that the framework provides useful short-range GHI guidance over the operational forecast horizon.

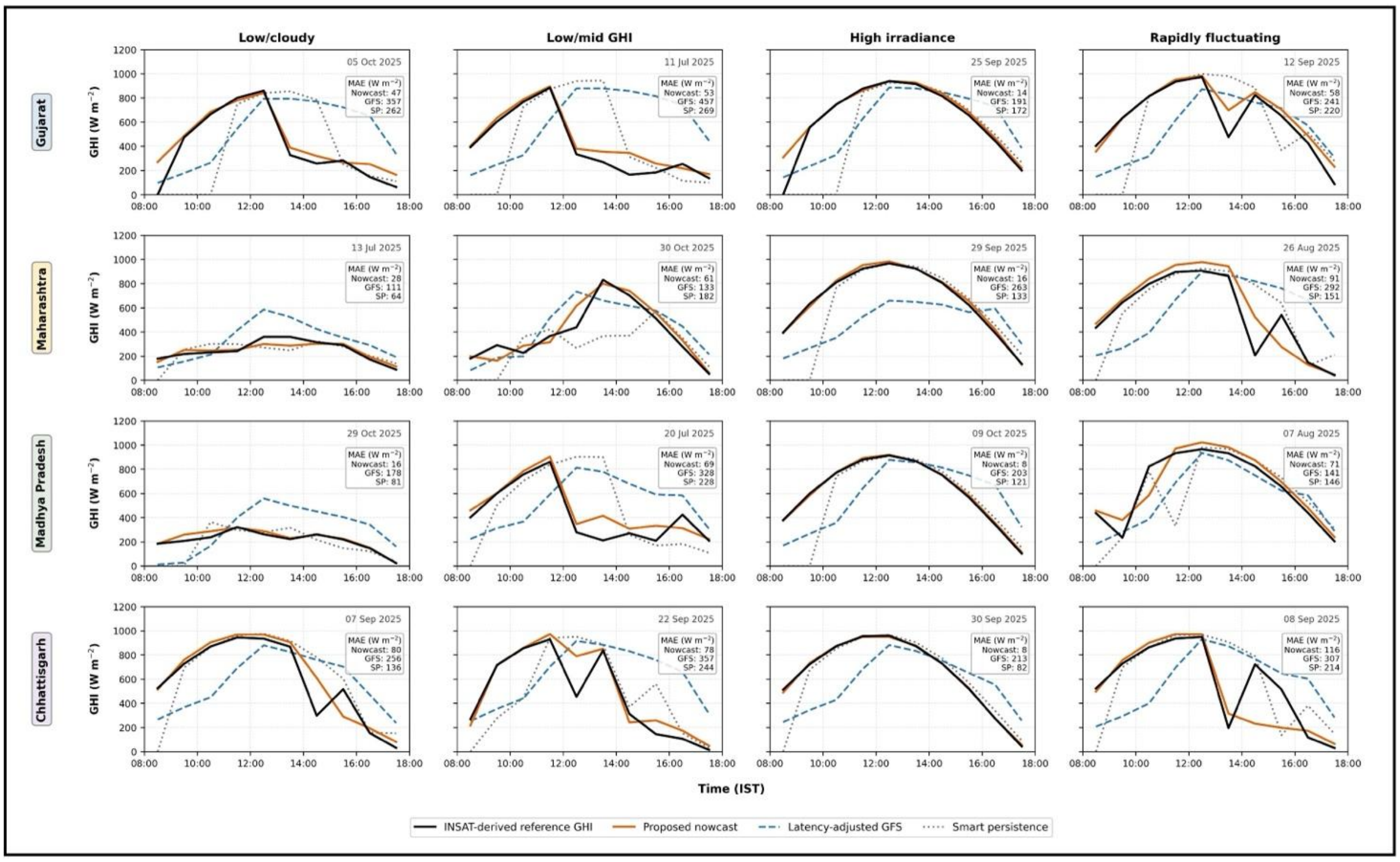

**Figure 6. Representative time-series case studies at solar site locations for the 120-min forecast lead.** Black lines show INSAT-derived reference GHI, orange lines show the proposed nowcast, blue dashed lines show latency-adjusted GFS, and grey dotted lines show smart persistence.

## *4.6 Spatial Case Studies of Gridded Nowcasts*

While the solar site time-series cases demonstrate the temporal behavior of the nowcasts at selected locations, the proposed framework is fundamentally a gridded satellite-based nowcasting system. Therefore, it is also important to examine whether the model reproduces the spatial structure of GHI across the regional domain. Figure 7 shows representative gridded cases from the test period for cloudy, clear-sky, and rapidly fluctuating conditions over the Gujarat domain at the 90-min forecast lead.

The selected cases represent different spatial cloud regimes. The cloudy case shows a widespread cloud-induced reduction in GHI; the clear-sky case represents a spatially uniform high-irradiance field, and the rapidly fluctuating case exhibits sharper irradiance gradients associated with the evolving cloud features. These three cases, therefore, provide a qualitative assessment of model behavior under different levels of spatial heterogeneity.

In the clear sky case, the proposed nowcast closely reproduces the high-GHI spatial field, with an nRMSE of 1.1%, indicating that the clear-sky-index formulation and GHI reconstruction preserve realistic irradiance magnitudes under weak cloud influence. In the cloudy case, the model captures the broad low-irradiance structure, although local differences remain near sharp cloud boundaries, giving an nRMSE of 24.3%. In the rapidly fluctuating case, the model retains the main spatial organization of the irradiance field, but errors increase in regions where cloud features evolve rapidly, resulting in an nRMSE of 16.0%.

This behavior is expected for deterministic satellite-based GHI nowcasting. Small spatial or temporal displacement errors in cloud position can produce large local GHI differences, especially near cloud edges where irradiance gradients are high. Overall, Figure 7 shows that the proposed nowcasting framework preserves the main gridded irradiance structure across different cloud regimes, while the largest local errors occur near the sharp and rapidly evolving cloud features.

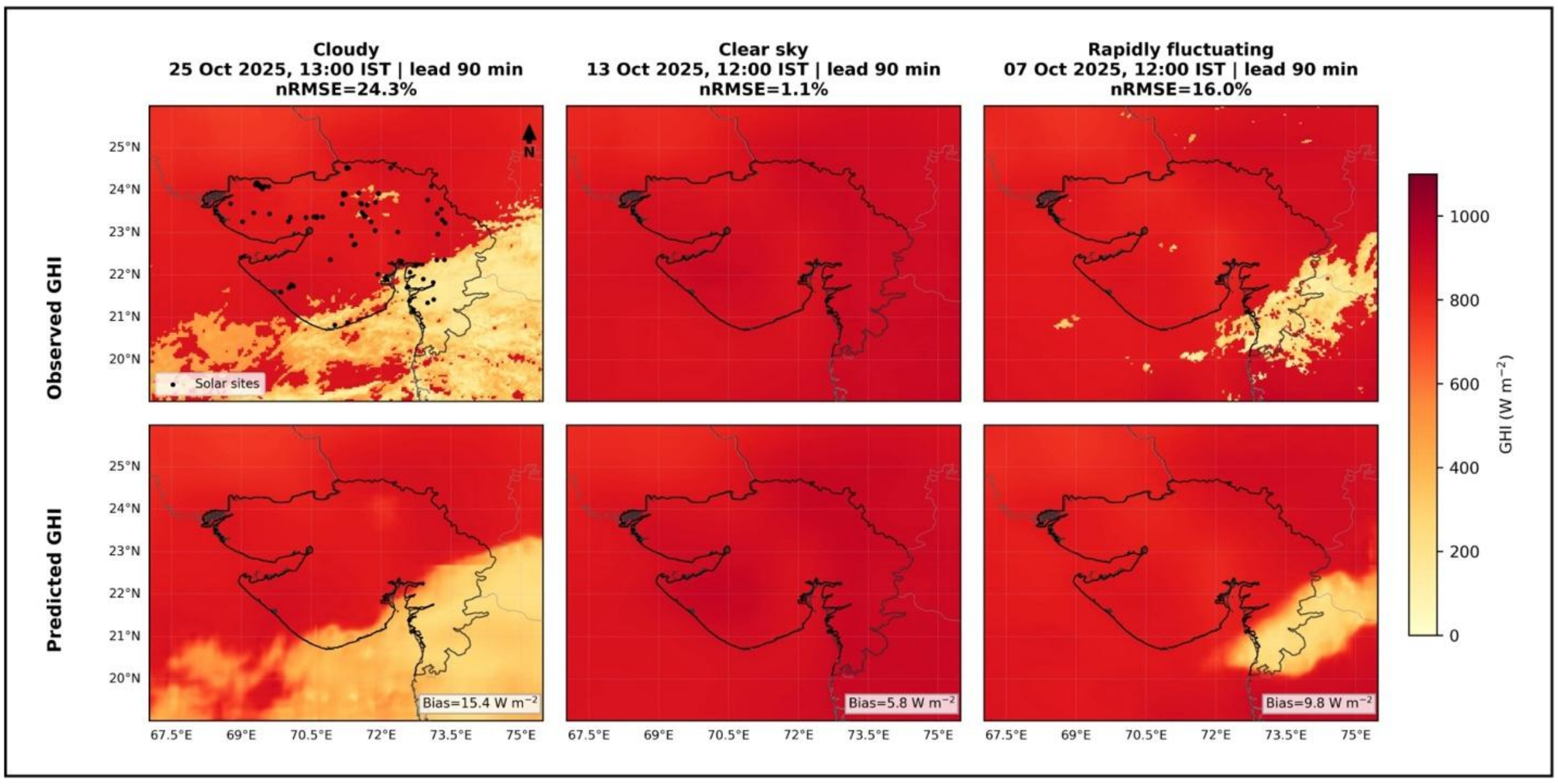

**Figure 7. Spatial case studies of gridded GHI nowcasts over the Gujarat domain at the 90-min forecast lead.** The top row shows INSAT-derived reference GHI, and the bottom row shows the proposed nowcast GHI for cloudy, clear sky, and rapidly fluctuating conditions selected from the test period.

## *4.7 Lead-wise spatial evolution of gridded nowcasts*

The spatial cases show nowcast behavior under different cloud regimes at selected lead times. To further assess whether the predicted spatial structure remains coherent as forecast lead increases, Figure 8 shows a representative Gujarat-domain case initialized at 11:30 IST on 5 August 2025. The figure compares the gridded fields at 75, 105, 135, and 180 min leads, corresponding to valid times from 12:45 to 14:30 IST. These lead times fall within the latency-adjusted operational forecast horizon. Similar lead-wise spatial case studies for the Maharashtra, Madhya Pradesh, and Chhattisgarh domains are provided in Supplementary Figures S3–S5.

The INSAT-derived reference fields show strong cloud-induced spatial variability, with lower GHI over cloud-affected regions and higher GHI over relatively clearer areas. The proposed nowcast reproduces the broad contrast between low- and high-irradiance regions across the forecast sequence. Although the predicted fields are smoother than the reference fields, the main spatial organization of the irradiance pattern is preserved from 75 to 180 min leads.

The error maps show that larger local differences occur near the sharp cloud boundaries and rapidly changing cloud features, where small displacement errors in cloud position or timing can produce large local GHI differences. The case-wise nRMSE remains nearly stable across the four lead times, ranging from 31.9% to 32.6%, indicating that the proposed nowcasting framework maintains spatially coherent forecasts across this example sequence. Overall, Figure 8 supports the lead-wise quantitative results by showing that the nowcast preserves the main gridded GHI structure across the latency-adjusted forecast horizon.

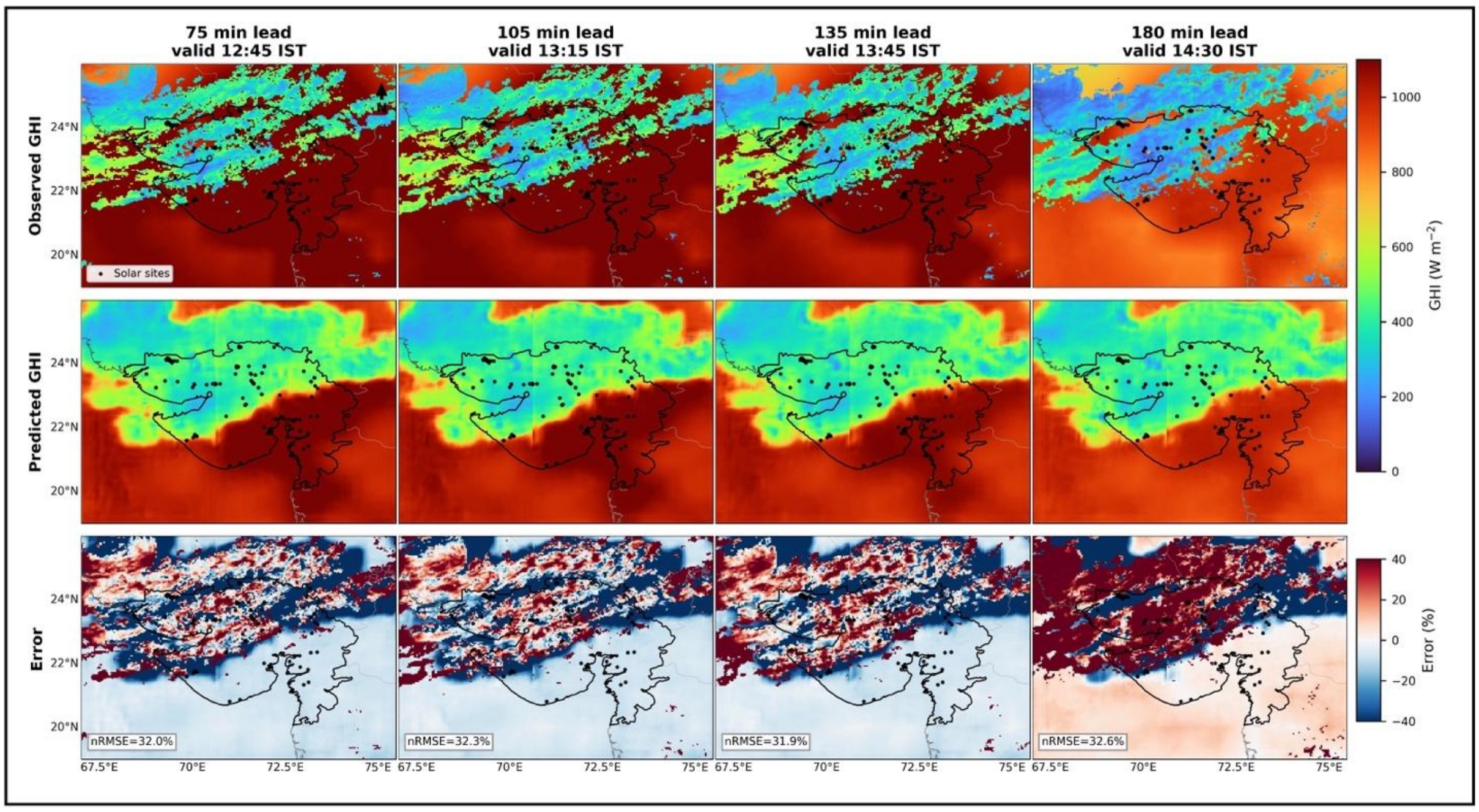

**Figure 8. Lead-wise spatial evolution of a representative gridded GHI nowcast over the Gujarat domain.** Rows show INSAT-derived reference GHI, Nowcast-predicted GHI, and relative error for forecast lead times of 75, 105, 135, and 180 min. The case was initialized at 11:30 IST on 5 August 2025. Black points indicate solar-site locations.

# 5. Conclusion

This study developed a latency-aware, physically consistent satellite-based nowcasting framework for gridded GHI prediction over four solar-resource regions in western and central India: Gujarat, Maharashtra, Madhya Pradesh, and Chhattisgarh. The framework combines multi-year INSAT/MOSDAC observations with solar geometry information, cloud-mask features, clear sky irradiance, and clear sky index learning. Instead of directly forecasting GHI, the model predicts future clear sky index fields and reconstructs GHI from the corresponding future clear sky irradiance. This formulation separates deterministic solar geometry effects from cloud-induced irradiance variability.

The proposed framework showed consistent skill over the latency-adjusted 75 to 180 min forecast horizon. This horizon is important operationally because, after accounting for the approximate 1-hour satellite data latency, it still provides up to 2 hours of actionable GHI guidance for solar-power scheduling and grid-planning decisions. Over the gridded regional domains, the proposed nowcast achieved an overall MAE of 83.9 W $m^{-2}$, RMSE of 144.1 W $m^{-2}$, and nRMSE of 30.4%, reducing RMSE by 47.1% relative to the latency-adjusted GFS and 43.6% relative to the smart persistence. The improvement over smart persistence is important because the smart persistence already accounts for the deterministic change in solar geometry. Therefore, the added skill indicates that the model learns useful short-term cloud evolution information from recent satellite sequences.

The assessment at solar site locations showed that the gridded nowcasts remain useful when sampled at the solar energy-relevant coordinates. Across the 236 solar site locations, the proposed nowcasting framework achieved an overall MAE of 82.6 W $m^{-2}$, RMSE of 139.9 W $m^{-2}$, nMAE of 17.2%, and nRMSE of 29.0%, with a small bias of −4.6 W $m^{-2}$. At these locations, RMSE was reduced by 47.1% relative to latency-adjusted GFS and 46.8% relative to smart persistence. Seasonal and time-of-day performance analyses, time-series cases, and spatial case studies further showed that the framework preserves the main temporal and spatial structure of cloud-induced GHI variability.

The study also highlights the difficulty of deterministic satellite-based GHI nowcasting under rapidly evolving and spatially heterogeneous cloud conditions. Larger local errors occur near the sharp cloud boundaries, where small spatial or temporal displacement errors in cloud position can produce large local GHI differences. Future work should include validation against independent ground-based irradiance measurements, comparison with alternative deep-learning architectures such as U-Net, CNN encoder–decoder, and transformer-based models, and development of hybrid forecasting strategies that combine persistence-based methods at the shortest lead times with satellite-based deep learning over the latency-adjusted forecast horizon. Overall, the results demonstrate that geostationary satellite observations, clear sky index learning, and spatiotemporal deep learning can provide useful short-range gridded GHI nowcasts for cloud-variable solar resource regions.

## Acknowledgements

The authors gratefully acknowledge Vivek Pandey (Chief General Manager) and Abhijeet Prakash (Chief Manager) from Grid India for their valuable inputs and support related to grid operations and practical applications of the forecasting framework. The authors also acknowledge Dr. J. Indu (Associate professor, Dept. Of Civil Engineering) from IIT Bombay for her support and valuable discussions during this work. The authors gratefully acknowledge the funding support from Grid India for the research.

## Declaration of Competing Interest

The authors used ChatGPT (OpenAI) to improve the clarity and grammatical quality of the academic language in certain sections of the first version of this manuscript. The paper was then revised through multiple rounds by the authors in multiple rounds. The authors take full responsibility for the final published article.

## References

Agüera-Pérez, A., Espinosa-Gavira, M.J., Palomares-Salas, J.C., González-de-la-Rosa, J.J., Sierra-Fernández, J.M., Florencias-Oliveros, O., 2024. Meteorological contexts in the analysis of cloud-induced photovoltaic transients: A review. Renewable and Sustainable Energy Reviews. https://doi.org/10.1016/j.rser.2024.114689

Beck, H.E., Zimmermann, N.E., McVicar, T.R., Vergopolan, N., Berg, A., Wood, E.F., 2018. Present and future köppen-geiger climate classification maps at 1-km resolution. Sci. Data 5. https://doi.org/10.1038/sdata.2018.214

Chu, Y., Li, M., Coimbra, C.F.M., Feng, D., Wang, H., 2021. Intra-hour irradiance forecasting techniques for solar power integration: A review. iScience 24, 103136. https://doi.org/10.1016/j.isci

Cui, Y., Wang, P., Fokke Meirink, J., Ntantis, N., Wijnands, J.S., 2024. Solar radiation nowcasting based on geostationary satellite images and deep learning models. Solar Energy 282. https://doi.org/10.1016/j.solener.2024.112866

Diagne, M., David, M., Lauret, P., Boland, J., Schmutz, N., 2013. Review of solar irradiance forecasting methods and a proposition for small-scale insular grids. Renewable and Sustainable Energy Reviews. https://doi.org/10.1016/j.rser.2013.06.042

F. Holmgren, W., W. Hansen, C., A. Mikofski, M., 2018. pvlib python: a python package for modeling solar energy systems. J. Open Source Softw. 3, 884. https://doi.org/10.21105/joss.00884

Gallo, R., Castangia, M., Macii, A., Macii, E., Patti, E., Aliberti, A., 2022. Solar radiation forecasting with deep learning techniques integrating geostationary satellite images. Eng. Appl. Artif. Intell. 116. https://doi.org/10.1016/j.engappai.2022.105493

Government of India, 2022. India’s Long-Term Low-Carbon Development Strategy.

Hategan, S.M., Stefu, N., Paulescu, M., 2023. Calibration of GFS Solar Irradiation Forecasts: A Case Study in Romania. Energies (Basel). 16. https://doi.org/10.3390/en16114290

Haurwitz, B., 1945. Insolation in Relation to Cloudiness and Cloud Density. Journal of Meteorology 2, 154–166.

Huang, G., Li, Z., Li, X., Liang, S., Yang, K., Wang, D., Zhang, Y., 2019. Estimating surface solar irradiance from satellites: Past, present, and future perspectives. Remote Sens. Environ. 233. https://doi.org/10.1016/j.rse.2019.111371

Inman, R.H., Pedro, H.T.C., Coimbra, C.F.M., 2013. Solar forecasting methods for renewable energy integration. Prog. Energy Combust. Sci. https://doi.org/10.1016/j.pecs.2013.06.002

Kamath, H.G., Srinivasan, J., 2020. Validation of global irradiance derived from INSAT-3D over India. Solar Energy 202, 45–54. https://doi.org/10.1016/j.solener.2020.03.084

Li, R., Wang, D., Wang, Z., Liang, S., Li, Z., Xie, Y., He, J., 2025. Transformer approach to nowcasting solar energy using geostationary satellite data. Appl. Energy 377. https://doi.org/10.1016/j.apenergy.2024.124387

Liu, W., Liu, Y., Zhou, X., Xie, Y., Han, Y., Yoo, S., Sengupta, M., 2021. Use of physics to improve solar forecast: Physics-informed persistence models for simultaneously forecasting GHI, DNI, and DHI. Solar Energy 215, 252–265. https://doi.org/10.1016/j.solener.2020.12.045

Loshchilov, I., Hutter, F., 2019. Decoupled Weight Decay Regularization.

Masoom, A., Kosmopoulos, P., Bansal, A., Kazadzis, S., 2020. Solar energy estimations in india using remote sensing technologies and validation with sun photometers in urban areas. Remote Sens. (Basel). 12. https://doi.org/10.3390/rs12020254

Ministry of New and Renewable Energy, 2026. Physical progress: State-wise installed capacity of renewable power as on 30.06.2026 [WWW Document]. URL https://mnre.gov.in/en/physical-progress/ (accessed 8.5.26).

MOSDAC, n.d. Meteorological & Oceanographic Satellite Data Archival Centre (MOSDAC) [WWW Document]. Space Applications Centre, Indian Space Research Organisation, Government of India. URL https://www.mosdac.gov.in/ (accessed 8.6.26).

National Centers for Environmental Prediction, n.d. The Global Forecast System (GFS) [WWW Document]. NOAA/National Weather Service. URL https://www.emc.ncep.noaa.gov/emc/pages/numerical_forecast_systems/gfs/documentation.php (accessed 8.5.26).

Rodríguez-Benítez, F.J., López-Cuesta, M., Arbizu-Barrena, C., Fernández-León, M.M., Pamos-Ureña, M., Tovar-Pescador, J., Santos-Alamillos, F.J., Pozo-Vázquez, D., 2021. Assessment of new solar radiation nowcasting methods based on sky-camera and satellite imagery. Appl. Energy 292. https://doi.org/10.1016/j.apenergy.2021.116838

Yang, D., Wang, W., Gueymard, C.A., Hong, T., Kleissl, J., Huang, J., Perez, M.J., Perez, R., Bright, J.M., Xia, X., van der Meer, D., Peters, I.M., 2022. A review of solar forecasting, its dependence on atmospheric sciences and implications for grid integration: Towards carbon neutrality. Renewable and Sustainable Energy Reviews. https://doi.org/10.1016/j.rser.2022.112348

# Supplementary Materials for

## Latency-Adjusted Physically Consistent Deep Learning for Short-Term Global Horizontal Irradiance Nowcasting for Solar Power

Sheetal Garg [1,2], Raghu Murtugudde [2,3], Biplab Banerjee[4], Subimal Ghosh[2,5,*]

[1]School of Computer Science, UPES, Dehradun, Uttarakhand – 248007, India

[2]Center for Climate Studies, Indian Institute of Technology Bombay, Mumbai 400076, India

[3]Earth System Science Interdisciplinary Center (ESSIC)/DOAS, University of Maryland, College Park, MD, United States of America

[4]Centre of Studies in Resources Engineering, Indian Institute of Technology Bombay, Mumbai – 400076, India

[5]Department of Civil Engineering, Indian Institute of Technology Bombay, Mumbai 400076, India

[*]Corresponding Author. Email: subimal@iitb.ac.in

**This PDF file includes:**

Supplementary text S1

Figs. S1 to S5

Tables S1 to S4

# Supplementary text S1

## *1. Evaluation Metrics*

Model performance was evaluated using reconstructed Global Horizontal Irradiance (GHI) obtained from the predicted clear-sky index and the corresponding future clear-sky irradiance. All evaluation metrics were calculated using the nowcast-predicted GHI and INSAT-derived reference GHI over valid daylight pixels. For the primary latency-adjusted evaluation, forecast lead times of 75, 90, 105, 120, 135, 150, 165, and 180 min were considered.

The mean absolute error (MAE), root-mean-square error (RMSE), and bias were calculated as:

$$MAE = \frac{1}{N}\sum_{n=1}^{N}\left|GHI_{pred,n} - GHI_{ref,n}\right| \tag{S1}$$

$$RMSE = \sqrt{\frac{1}{N}\sum_{n=1}^{N}\left(GHI_{pred,n} - GHI_{ref,n}\right)^2} \tag{S2}$$

$$Bias = \frac{1}{N}\sum_{n=1}^{N}\left(GHI_{pred,n} - GHI_{ref,n}\right) \tag{S3}$$

where (N) is the number of valid daylight samples, $(\mathrm{GHI}pred)$ *is the reconstructed nowcast GHI, and* $(\mathrm{GHI}ref)$is the INSAT-derived reference GHI.

The normalized error metrics were calculated by dividing MAE and RMSE by the mean INSAT-derived reference GHI over the same valid daylight samples:

$$nMAE = \frac{MAE}{\overline{GHI}_{ref}} \times 100 \tag{S4}$$

$$nRMSE = \frac{RMSE}{\overline{GHI}_{ref}} \times 100 \tag{S5}$$

The Pearson correlation coefficient (R) was used to quantify the linear association between predicted and reference GHI, while ($R^2$) was used as the coefficient of determination to quantify the fraction of variance in the reference GHI explained by the prediction.

Forecast skill was calculated as the percentage reduction in forecast error relative to the corresponding baseline:

$$Skill_E = \left(1 - \frac{E_{nowcasting}}{E_{baseline}}\right) \times 100 \tag{S6}$$

where (E) represents either MAE or RMSE. Skill was evaluated relative to latency-adjusted GFS, smart persistence, and conventional persistence. Positive skill indicates lower forecast error for the proposed nowcasting framework than for the corresponding baseline.

## *2. Seasonal and Time-of-Day Evaluation*

To assess the robustness of the proposed nowcasting framework under different atmospheric and irradiance conditions, performance was additionally evaluated by season and time of day. These analyses used the independent test period from 1 September 2024 to 31 October 2025 and the latency-adjusted forecast lead times of 75–180 min. Metrics were calculated over valid daylight pixels across the four regional domains using the same spatial masking and evaluation procedure as the primary gridded-domain assessment.

For the seasonal analysis, forecast samples were grouped according to their forecast valid time into four seasons: winter (January–February), pre-monsoon (March–May), monsoon (June–September), and post-monsoon (October–December). Performance metrics were then calculated by pooling the valid samples across the eight latency-adjusted forecast leads within each season.

For the time-of-day analysis, forecasts were grouped according to their forecast valid time in Indian Standard Time (IST). Performance was evaluated at 08:00, 12:00, and 16:00 IST. These times represent morning, midday, and afternoon irradiance conditions, respectively. For each valid time, metrics were calculated by pooling predictions from the 75–180 min forecast leads.

**Supplementary Table S1:** *Regional Nowcasting Domain Characteristics*

Supplementary Table S1. Spatial extent and grid dimensions of the four regional nowcasting domains. Grid size is reported as longitude × latitude. The final column gives the number of solar-site locations used for the nearest-grid-cell site-location assessment.

| Domain | Latitude range | Longitude range | Grid size (lon x lat) | Solar-site locations |
| --- | --- | --- | --- | --- |
| Gujarat | 19.0-26.0 N | 67.0-75.5 E | 225 × 200 | 138 |
| Maharashtra | 15.0-23.5 N | 71.5-81.5 E | 265 × 237 | 33 |
| Madhya Pradesh | 20.0-28.0 N | 73.0-84.0 E | 291 × 231 | 64 |
| Chhattisgarh | 16.5-25.5 N | 79.5-84.0 E | 119 × 254 | 1 |

**Supplementary Table S2.** *ConvLSTM Model Configuration*

Supplementary Table S2. Configuration of the ConvLSTM-based sequence-to-sequence encoder-decoder architecture used for physically consistent GHI nowcasting.

| Component | Value |
|---|---|
| Model type | ConvLSTM-based sequence-to-sequence encoder-decoder |
| Input sequence length | 16 frames |
| Input duration | 4 hours |
| Forecast sequence length | 12 frames |
| Forecast horizon | 15–180 min |
| Temporal resolution | 15 min |
| Input patch size | 120 × 120 pixels |
| Core evaluation region | 96 × 96 pixels |
| Input channels | 10 |
| Main recurrent layers | ConvLSTM2D |
| ConvLSTM filters | 32, 48, 48, 32 |
| Kernel size | 3 × 3 |
| Additional refinement | Dilated convolutional layers |
| Skip connection | Residual skip connection |
| Output layer | Conv3D |
| Target variable | Future clear-sky index, $k^*$ |

**Supplementary Figure S1.** *Regional Lead-Wise Forecast Skill Relative to Latency-Adjusted GFS*

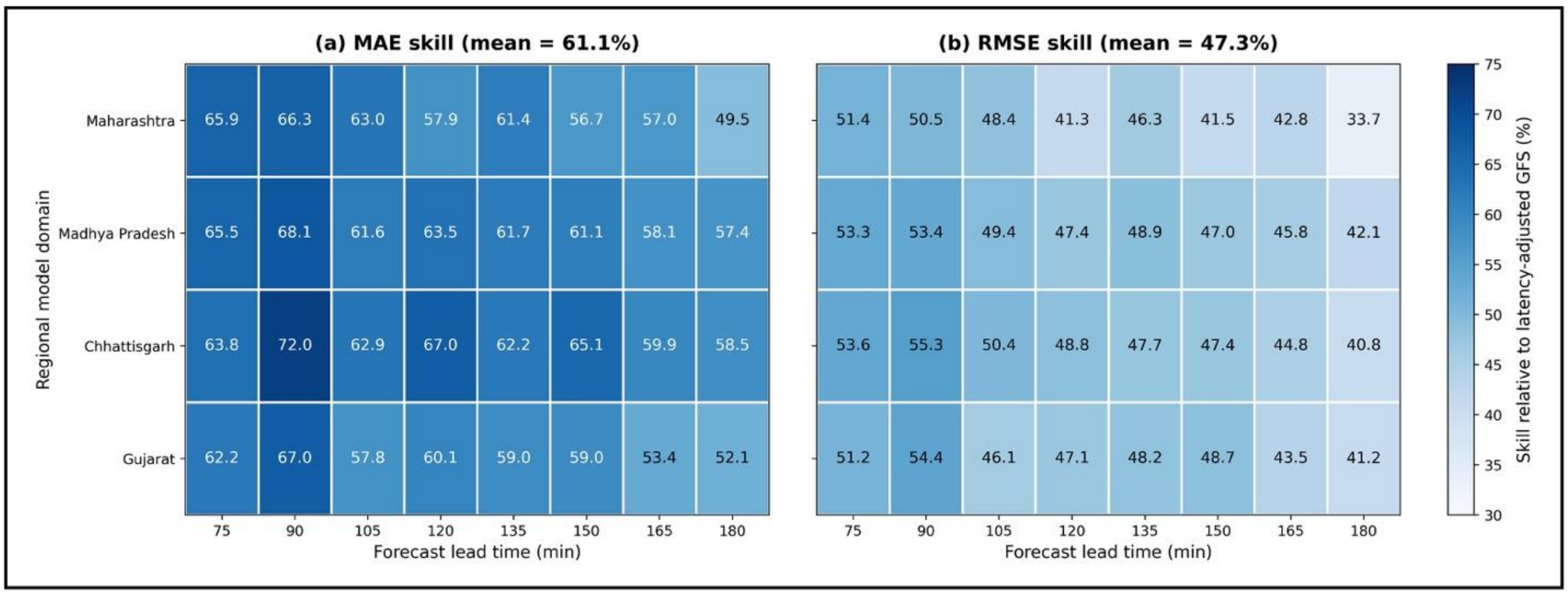

**Supplementary Figure S1.** Lead-wise forecast skill of the proposed nowcasting framework relative to latency-adjusted GFS over the operational 75–180 min forecast horizon. Panel (a) shows MAE skill and panel (b) shows RMSE skill across the four regional model domains. Positive skill indicates lower forecast error for the proposed nowcast relative to the availability-matched GFS forecast.

**Supplementary Table S3.** *Seasonal Nowcasting Performance*

| Season | Mean GHI (W $m^{-2}$) | MAE (W $m^{-2}$) | RMSE (W $m^{-2}$) | nMAE (%) | nRMSE (%) | Bias (W $m^{-2}$) | R | $R^2$ | RMSE skill vs GFS (%) | RMSE skill vs smart persistence (%) |
|---|---|---|---|---|---|---|---|---|---|---|
| Winter | 496.7 | 52.7 | 81.5 | 10.6 | 16.4 | −9.9 | 0.957 | 0.915 | 65.4 | 60.3 |
| Pre-monsoon | 548.0 | 80.1 | 134.9 | 14.6 | 24.6 | −1.4 | 0.921 | 0.848 | 51.3 | 48.5 |
| Monsoon | 397.0 | 110.3 | 183.9 | 27.8 | 46.3 | 10.4 | 0.835 | 0.685 | 36.6 | 31.1 |
| Post-monsoon | 494.7 | 67.9 | 114.2 | 13.7 | 23.1 | −4.1 | 0.928 | 0.861 | 56.1 | 57.1 |

The seasonal evaluation shows that forecast performance varies substantially with cloud regime. The lowest normalized errors occurred during winter, followed by post-monsoon and pre-monsoon conditions. Errors were largest during the monsoon season, consistent with the greater spatial and temporal variability associated with evolving monsoon cloud systems. Despite the increased difficulty during the monsoon, the nowcast retained positive RMSE skill relative to both latency-adjusted GFS and smart persistence.

**Supplementary Table S4.** *Time-of-Day Nowcasting Performance*

Supplementary Table S4. Time-of-day performance of the proposed GHI nowcasting framework at forecast valid times of 08:00, 12:00, and 16:00 IST over the latency-adjusted 75–180 min forecast horizon. Metrics were computed over valid daylight pixels across the four regional domains during the independent test period.

| Valid time (IST) | Mean GHI (W $m^{-2}$) | MAE (W $m^{-2}$) | RMSE (W $m^{-2}$) | nMAE (%) | nRMSE (%) | Bias (W $m^{-2}$) | R | $R^2$ | RMSE skill vs GFS (%) | RMSE skill vs smart persistence (%) |
|---|---|---|---|---|---|---|---|---|---|---|
| 08:00 | 208.1 | 59.8 | 93.1 | 28.7 | 44.7 | −11.5 | 0.786 | 0.554 | 31.7 | 62.4 |
| 12:00 | 720.7 | 101.0 | 189.4 | 14.0 | 26.3 | +26.3 | 0.790 | 0.600 | 26.9 | 9.9 |
| 16:00 | 363.2 | 72.3 | 109.5 | 19.9 | 30.2 | +53.3 | 0.804 | 0.495 | 63.6 | 16.8 |

The time-of-day analysis highlights the dependence of normalized forecast error on the magnitude of the background irradiance. At 08:00 IST, the model produced the lowest absolute RMSE, although the lower mean GHI resulted in a comparatively larger normalized RMSE. At 12:00 IST, absolute errors were larger, but the higher mean irradiance resulted in the lowest nRMSE among the three evaluated times. Performance at 16:00 IST was intermediate. The nowcast retained positive RMSE skill relative to both latency-adjusted GFS and smart persistence at all three evaluated times.

**Supplementary Figure S2.** *Seasonal Mean Diurnal GHI Cycles*

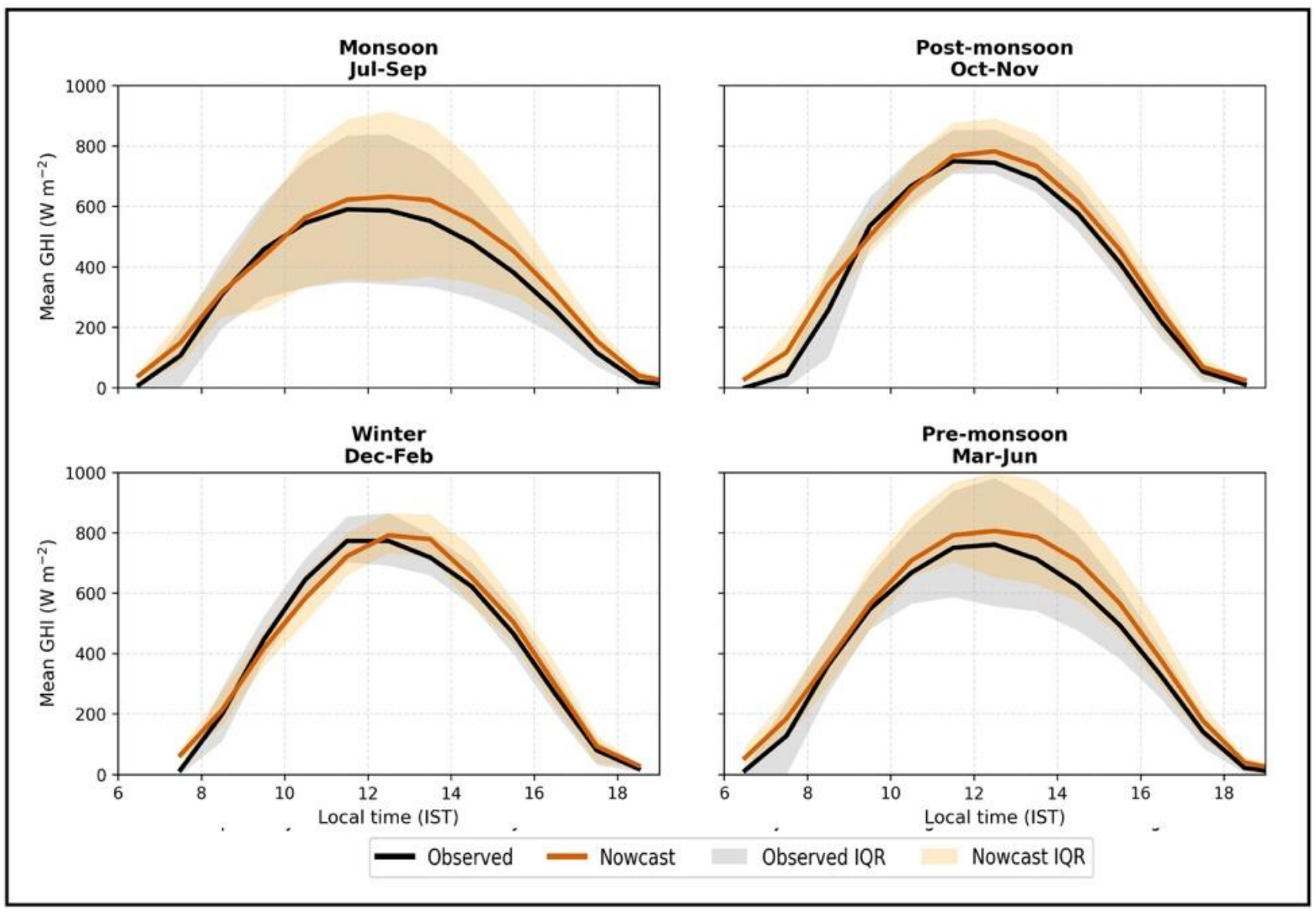

Supplementary Figure S2. Seasonal mean diurnal cycle of GHI at the 120-min nowcast lead. Black lines show INSAT-derived reference GHI, and orange lines show the proposed nowcast. Shaded regions indicate the interquartile range for the reference and nowcast distributions. The panels show monsoon, post-monsoon, winter, and pre-monsoon conditions.

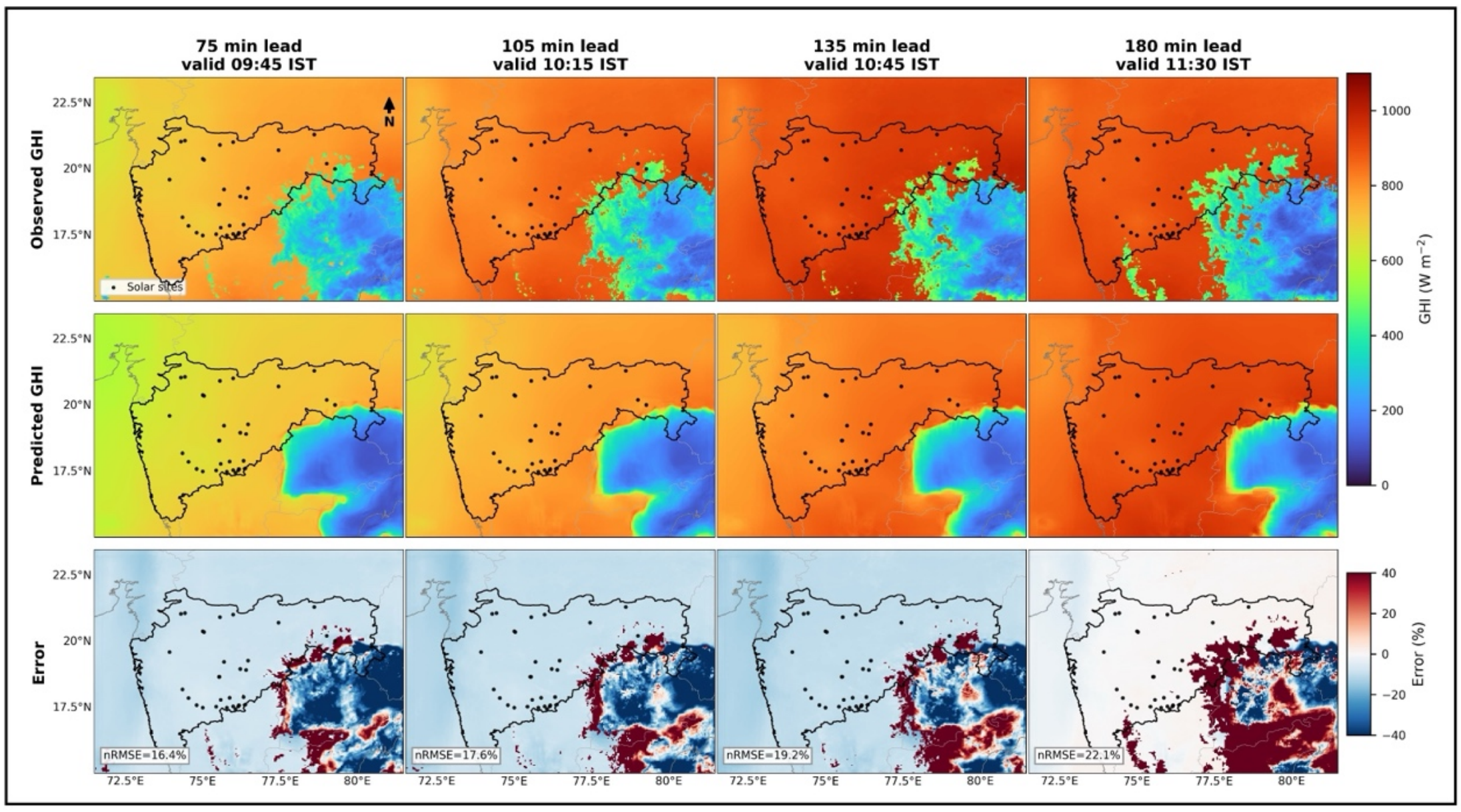

**Supplementary Figure S3.** Lead-wise spatial evolution of a representative gridded GHI nowcast over the **Maharashtra** domain. Rows show INSAT-derived reference GHI, nowcast-predicted GHI, and relative error for forecast lead times of 75, 105, 135, and 180 min. The case was initialized at **08:30 IST on 13 October 2025**. Black points indicate solar-site locations.

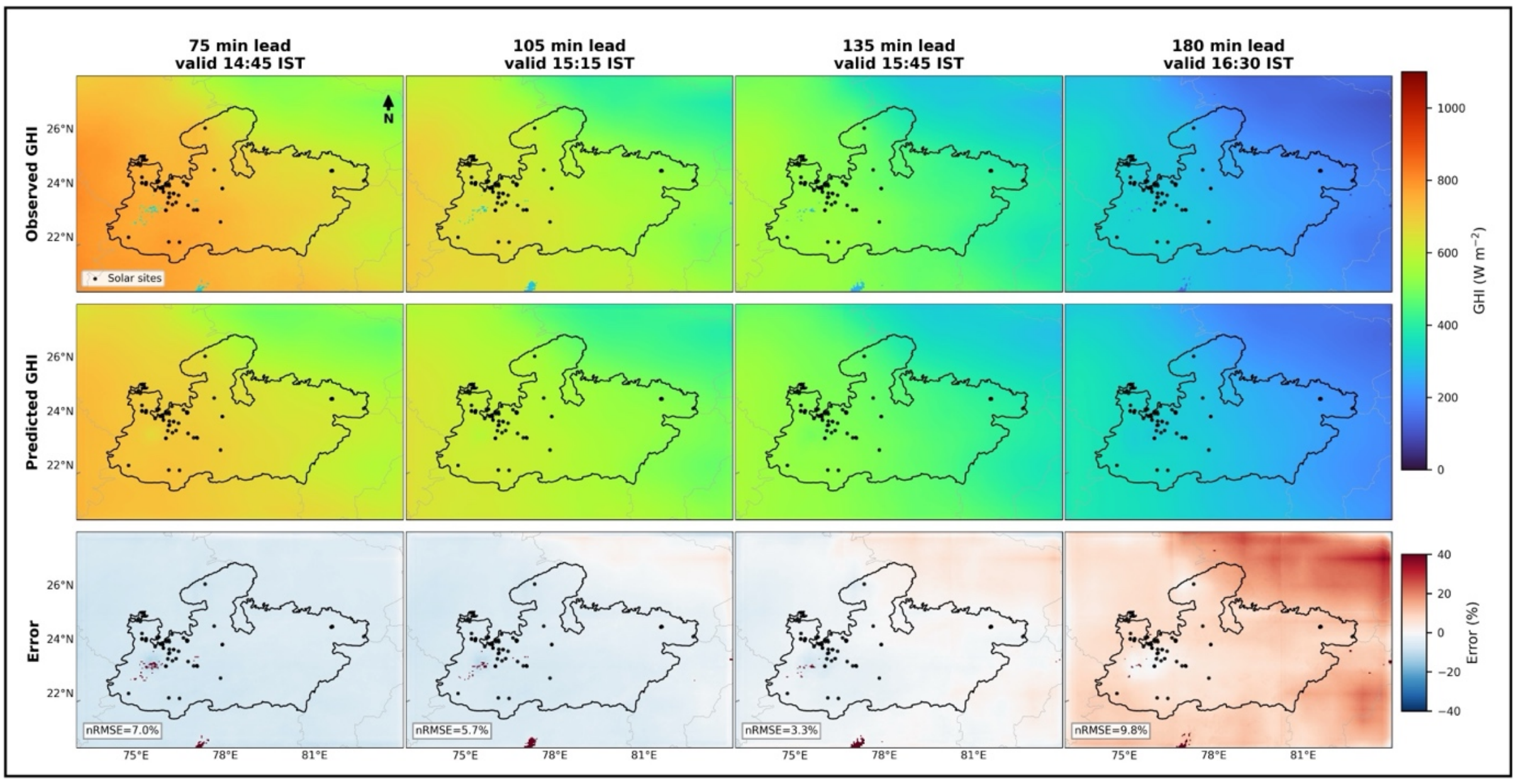

**Supplementary Figure S4.** Lead-wise spatial evolution of a representative gridded GHI nowcast over the **Madhya Pradesh** domain. Rows show INSAT-derived reference GHI, nowcast-predicted GHI, and relative error for forecast lead times of 75, 105, 135, and 180 min. The case was initialized at **13:30 IST on 14 October 2025**. Black points indicate solar-site locations.

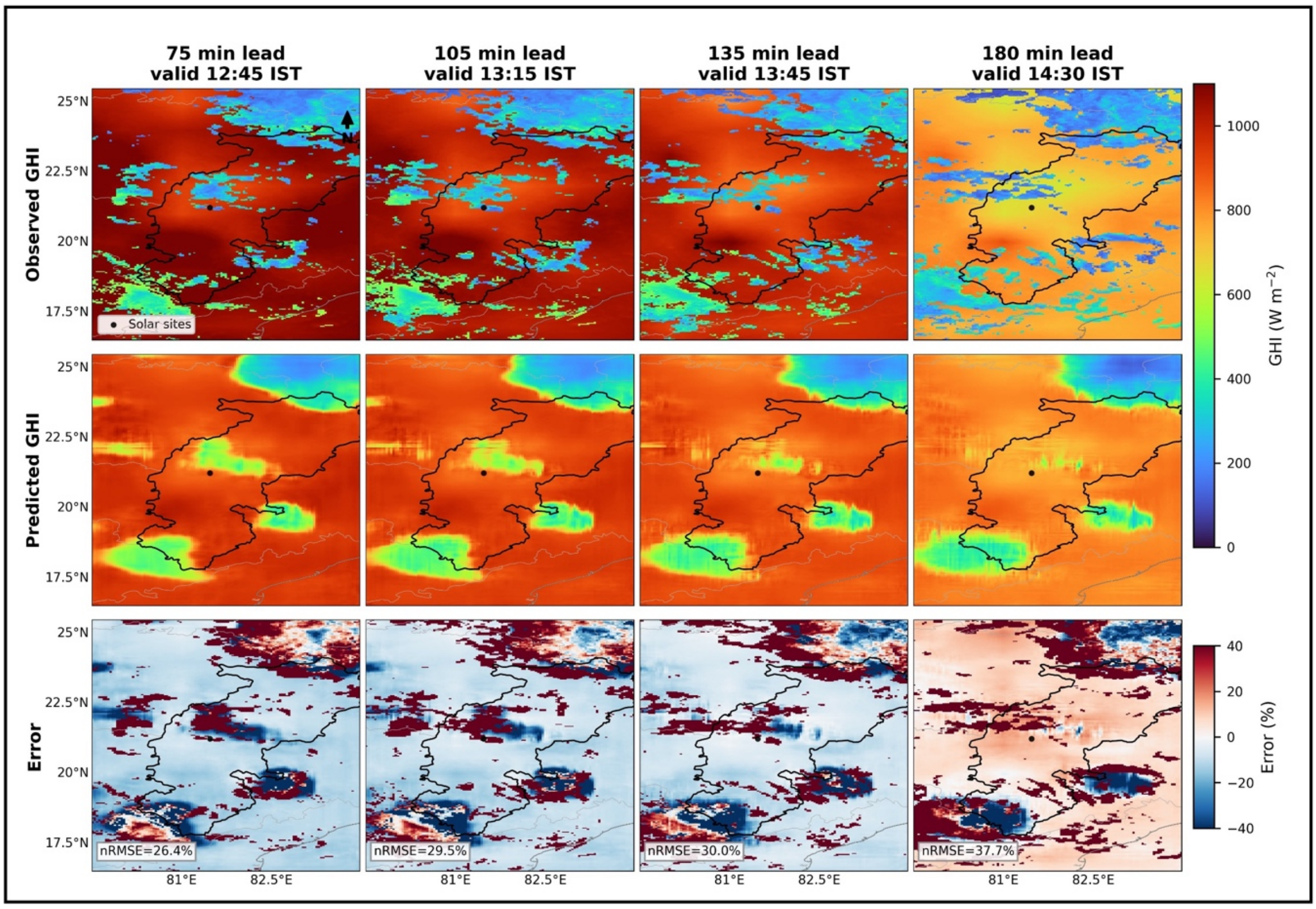

**Supplementary Figure S5.** Lead-wise spatial evolution of a representative gridded GHI nowcast over the **Chhattisgarh** domain. Rows show INSAT-derived reference GHI, nowcast-predicted GHI, and relative error for forecast lead times of 75, 105, 135, and 180 min. The case was initialized at **11:30 IST on 01 August 2025**. Black points indicate solar-site locations.